\documentclass[a4paper,11pt]{article}
\usepackage[T1]{fontenc}
\usepackage{lmodern}
\usepackage{amssymb,amsmath,amsthm,mathrsfs}
\usepackage{graphicx,booktabs,tabularx,placeins}
\usepackage{tikz}
\usepackage{microtype}
\usepackage[dvipsnames]{xcolor}
\usepackage[round,authoryear]{natbib}
\usepackage[colorlinks=true,linkcolor=MidnightBlue,citecolor=BrickRed,urlcolor=MidnightBlue]{hyperref}
\usepackage[left=1in,right=1in,top=1in,bottom=1in]{geometry}
\usepackage{sectsty}
\allsectionsfont{\sffamily\mdseries\upshape}

\newcommand{\Aut}{\mathsf{Aut}}
\newcommand{\End}{\mathsf{End}}

\newcommand{\Tr}{\mathsf{Tr}}
\newcommand{\SU}{\mathrm{SU}}
\newcommand{\U}{\mathrm{U}}

\newcommand{\Z}{\mathbb{Z}}
\newcommand{\R}{\mathbb{R}}
\newcommand{\C}{\mathbb{C}}
\newcommand{\GSM}{G_{\mathrm{SM}}}
\renewcommand{\d}{\mathrm{d}}
\newcommand{\be}{\begin{equation}}
\newcommand{\ee}{\end{equation}}

\newtheorem{proposition}{Proposition}

\title{\sffamily Geometry First and the Global Form of the\\ Standard Model Gauge Group}
\author{Henrique Gomes\\
\normalsize{Lichtenberg Center, University of Bonn, and Oriel College, University of Oxford.}}
\date{December 2026}
\hypersetup{pdftitle={Geometry First and the Global Form of the Standard Model Gauge Group},pdfauthor={Henrique Gomes}}

\begin{document}
\maketitle

\begin{abstract}
\noindent In the \emph{geometry-first} approach to gauge theory, the gauge group is not postulated. For most purposes it can be omitted, and where it is needed it is recovered as the group of automorphisms of certain geometrical structures on the internal spaces, just as the orthogonal group can often be omitted in Riemannian geometry, and is recovered from the inner product on the tangent spaces. In previous work, I
gave such an account of the Standard Model, but I said that it could recover only the
group $\SU(3)\times\SU(2)\times\U(1)$, whereas there are four possible groups, all with
the same Lie algebra, that are compatible with the known particles.

Here I show that geometry-first can recover all four groups, once we drop a tacit but unnecessary
assumption that I had previously endorsed: that the geometrical structures of the colour
and weak bundles are independent of each other. In particular, if the direct
sum of these two bundles is endowed with only a single background volume form, we recover the quotient of the above group by $\Z_6$. This volume form also accounts for a curious regularity in the
hypercharges of the known particles: namely, that in units of the hypercharge of
the left-handed quarks they are all integers, and each of these integers is
determined, up to a multiple of six, by the colour and weak representations of
the particle.

But are there reasons for introducing this volume form, other than
that it recovers the quotient? I argue that, given a particular assignment of the
fermions and the Higgs to tensor bundles, there are two such independently sufficient reasons: the existence of an up-type Yukawa coupling, and the cancellation of the mixed
gauge--gravitational anomaly. Nonetheless, these reasons do not settle the question of the
global form, since they apply equally if the two bundles that share the volume form are not
fundamental, but constructed from the bundles of one of the other three theories. But since
all the known matter fields can be constructed from these two bundles alone, we have a good reason for taking them to be fundamental; and, as I show, a
single magnetic charge could confirm that they are.
\end{abstract}

\section{The question}\label{sec:intro}

This paper is about the relation between the gauge group of the Standard Model and
the geometry of its internal spaces. In the usual presentation, which I will call
\emph{symmetry-first}, the group, most often $\SU(3)\times\SU(2)\times\U(1)$, comes first,
 and then, for each species of particle, a
representation of this group. For instance, the left-handed quarks and the
left-handed leptons are different sorts of particles; and yet, once we have a prescription for
the parallel transport of the weak isospin of the quarks, we also have one for that of the leptons.
In the symmetry-first approach, this is because both transform (in the fundamental representation of)
the \emph{same} $\SU(2)$.

In general relativity there is a similar circumstance, but its usual explanation is
different. For example, once we have a prescription for the parallel transport of
tangent vectors, we also have one for the parallel transport of the electromagnetic
field tensor, $F_{ab}$. That is because $F_{ab}$, at each point, is a map that takes two tangent
vectors to a number; and so, to parallel transport $F_{ab}$ along a curve, we require
that it give the same number when applied to any two parallel transported vectors.
This explanation does not need to mention a group. Similarly, we can endow the tangent
spaces not only with a metric but perhaps also with an orientation, without mentioning
the group of linear transformations that
preserves these structures. (For a four-dimensional Lorentzian manifold, it is
$\mathrm O(1,3)$, or $\mathrm{SO}(1,3)$ if we include the orientation.)

In previous work \citep{Gomes_internal,Gomes_particles}, I argued that gauge
theory admits an explanation of this second kind. That is: we endow a few
`internal' vector bundles over spacetime with geometrical structure (e.g.\ with an
inner product on each fibre), and take the matter fields to be sections of tensor bundles
constructed from these few bundles. Thus the bundles of the left-handed quarks and of the left-handed
leptons are both constructed from the same weak bundle, and so a single covariant derivative on this
bundle determines how the weak isospin of each is parallel transported. Here the group comes second, as the group of
automorphisms of the original fibres; and how a given field transforms under these
automorphisms is determined by \emph{which} tensor it is. I will call this the
\emph{geometry-first} approach.

If we were only interested in developing explanations within this approach, we would hardly
need to mention the group: the bundles, their geometrical structures, and their covariant
derivatives suffice to describe how the matter fields are parallel transported and how they
interact. Nonetheless, it is important that we can recover the group, since this allows us to compare the
approach with the symmetry-first one, and to show that it can do the same work. And here the
comparison is particularly important, since the question of the global form is usually posed
as a question about groups.

In this paper, I want to investigate to what extent this approach can also account for
certain relations between the charges of quite different species of particles. For
instance, the up and down antiquarks have the same colour and weak representations,
and their hypercharges, in units of the hypercharge of the left-handed quarks, are
$-4$ and $2$, respectively. That these two numbers differ by six is an instance of a
more general regularity, namely, that in these units: (i) all the known hypercharges
are integers; and (ii) the colour and weak representations of a particle determine
its hypercharge up to a multiple of six.

But there is a fairly obvious objection to explanations of this kind: that they come too
cheaply. For \emph{any} compact Lie group is the group of linear maps that preserve some
collection of tensors on a vector space: this is a consequence of Chevalley's theorem
(cf.\ \S\ref{sec:primer}). So I could have started from whichever group I wanted, found a
suitable collection of tensors, endowed my vector space with these tensors, and then
`derived' the group from them, without mentioning how I had found them. And it is hard to
see what, if anything, such a derivation would explain.

As it happens, in the case of the Standard Model my own worry was a
different one: that geometry-first gave me \emph{too little} freedom. The
known particles are compatible with four non-isomorphic gauge groups, all
with the same Lie algebra (\S\ref{sec:labels}), and experiment has yet to
decide among them. But the construction of \citet{Gomes_particles} yielded
only the product $\SU(3)\times\SU(2)\times\U(1)$; and so I took it that, were
experiment to decide in favour of any one of the other three groups,
geometry-first would be in trouble.

In that paper I had associated a bundle to each of the three types of
charge, i.e.\ colour, weak isospin and hypercharge. I had tacitly assumed
that the geometrical structure of each could be specified quite
independently of that of the other two. But why should this be so?
Take, for instance, a volume form on the direct sum of the colour and
weak bundles. This does not give us a volume form on either bundle.
But, at each point, once I choose a unit volume element for colour I
have no further choice of a volume element for weak isospin. And if I
multiply the first by a phase I have to multiply the second by the
inverse phase. I will show in \S\ref{sec:unified} that we thereby obtain
the quotient by $\Z_6$ (the two remaining quotients are also obtained
there), and in \S\ref{sec:density} how the dependence of a field on
this choice is measured by its hypercharge.

This way of thinking about the particles is also of interest independently of the
question of the global form, and I will illustrate this with two questions about the
electron. First, what has the right-handed electron to do with colour? And second, must a
left-handed electron come back as an electron, if it is parallel transported around a
closed loop?

Regarding the first question, the obvious answer is that the right-handed electron has
nothing to do with colour, since it is a colour singlet, i.e.\ it is unaffected by the transformations in $\SU(3)$. But these transformations do not affect a
volume element of colour space either; and indeed I will argue, in \S\ref{sec:forms}, that the
right-handed electron, apart from its spinor index, can be taken to be just such a volume
element.

Regarding the second question, recall that the left-handed electron and neutrino are usually said to form a
doublet. In the geometry-first approach, this means that there is only \emph{one} field, with
values in a two-dimensional space; and that we need a preferred direction in this space in
order to say how much of the field, at a given point, is electron and how much is neutrino.
It is the Higgs that supplies this direction. But parallel transport need not take the
direction of the Higgs at one point to its direction at another.\footnote{We cannot require the Higgs field itself to be covariantly constant, since its kinetic term would then vanish identically, and could not add a Higgs-dependent term to the dynamics of the covariant derivative, i.e.\ in the usual terminology, `give mass' to the vector bosons; see \citet{Gomes_particles}.}
Thus, even \emph{after} symmetry breaking, what comes back may be a mixture
of electron and neutrino (\S\ref{sec:mixing}).

Of course, in showing that geometry-first can accommodate all four
groups, I seem to have aggravated the initial worry, that
explanations of this sort come too cheaply. Admittedly, the discovery of two particles with
incommensurable charges under a single abelian factor would have
counted against the approach (\S\ref{sec:quantisation}). But this hardly answers the objection, since I might still have introduced the
shared volume form just because I wanted to recover the quotient.

But surely how I came by the volume form is of little consequence.
Suppose, for instance, that I had been quite ignorant of the regularity
in the hypercharges. Would I still have had reason to introduce this
volume form? I believe I would. For, given
the matter bundles of \S\ref{sec:assembly}, we would have needed
the very same volume form in order to write down one of the observed
interactions, namely, the Yukawa term of the up quark; and we would have needed it again in order for the mixed
gauge--gravitational anomaly to cancel. (These are the matter bundles of $\SU(5)$ unification, and so I also ask, in \S\ref{sec:dynamical}, what more we would have to assume to obtain a unified theory.)

But it would be too quick to conclude that we then have two arguments for the quotient by $\Z_6$. For, as I will show in
\S\ref{sec:primitive}, two bundles that share a volume form can also be constructed from the three independent bundles that gave us the
product group, and in terms of the constructed bundles we can
write down the very same interactions. So there is a further question to be decided: whether the bundles that share a
volume form are themselves \emph{fundamental}, i.e.\ whether we start with
them or construct them from others. I will argue that the known matter fields give us a good reason for taking them to be fundamental; and, as it
turns out, a single magnetic charge could confirm that they are.

Here is how I will proceed. In \S\ref{sec:setting}, I introduce the four candidate groups, and
summarise how geometry-first recovers the product group. In \S\ref{sec:unified}, I recover the
quotient by $\Z_6$ from a volume form that is shared by the colour and weak bundles, show how the
regularity (i)--(ii) follows, and then recover the other two quotients. In \S\ref{sec:density}, I
interpret hypercharge as the dependence of a field on the complex orientations of these bundles, and answer
the two questions about the electron. In \S\ref{sec:empirical}, I assess what has thereby been explained,
and give the two reasons for introducing the shared volume form. In \S\ref{sec:primitive}, I argue that
the bundles that share it are fundamental, and describe a magnetic charge that could confirm this. \S\ref{sec:reach} concludes.

\section{The setting}\label{sec:setting}

\subsection{The four candidate groups}\label{sec:labels}

Different groups can have the same Lie algebra, the simplest example being that of $\SU(2)$ and $\mathrm{SO}(3)$. The latter is obtained from the former by identifying
antipodal points on the three-sphere, i.e.\
$\mathrm{SO}(3)=\SU(2)/\Z_2$, where $\Z_2=\{\mathbf 1,-\mathbf 1\}$.
But these groups differ in their representations, since $-\mathbf 1$ acts as
the identity on vectors, but changes the sign of a spinor. We say that the
vector representation of $\SU(2)$ \emph{projects} to the quotient, whereas
the spin-$\tfrac12$ representation does not.

More generally, to take the quotient of a group by a finite subgroup
$\Gamma$ of its \emph{centre}\footnote{The centre consists of the elements
that commute with every element of the group. For $\U(1)$, it is the whole of
$\U(1)$; for $\SU(n)$, it consists of the scalar matrices $\omega\mathbf 1_n$
with $\omega^n=1$, and is therefore isomorphic to $\Z_n$.} is to identify $g$
with $g\gamma$, for each $\gamma\in\Gamma$. So a representation projects to
the quotient if and only if every element of $\Gamma$ acts as the identity.
Since these identifications do not affect the Lie algebra, several groups can share one Lie algebra, and the choice amongst these groups is called the
choice of \emph{global form}.

In the case of the Standard Model, let us first consider the two left-handed
doublets of one generation of fermions. Both transform in the fundamental
representation $\mathbf 2$ of $\SU(2)$; but the quark doublet comes in three
colours, while the lepton doublet is a colour singlet. If we write
$(\mathbf r_3,\mathbf r_2,Y)$ for the colour representation, the weak
representation and the hypercharge, in that order, we have for the
left-handed quark doublet
\be\label{eq:qL}
q_L=(\mathbf 3,\mathbf 2,\tfrac16)\ee
and for the left-handed lepton doublet
\be \ell_L=(\mathbf 1,\mathbf 2,-\tfrac12).\ee
Here $\mathbf 3$ is the fundamental representation of $\SU(3)$, i.e.\ the
triplet; its dual, the antitriplet, will be denoted by $\bar{\mathbf 3}$; and
$\mathbf 1$ is the trivial representation.
The fermions come in three
generations with identical quantum numbers, and the Higgs is a scalar
\be h=(\mathbf 1,\mathbf 2,\tfrac12).\ee
I should make two remarks about these labels. First,
we represent right-handed Weyl fields by their left-handed charge conjugates,
which transform in the dual internal representation. We label the charge-conjugate
field with a superscript $c$, so the right-handed up quark
\be u_R=(\mathbf 3,\mathbf 1,\tfrac23)\ee
 becomes
\be u^c=(\bar{\mathbf 3},\mathbf 1,-\tfrac23).\ee
Second, we choose units in which the hypercharge of $q_L$ is
$\tfrac16$. So `up to a multiple of six' in \S\ref{sec:intro} should be understood as `up to an
integer' from now on. Taking $q_L$ to have weight one under the
$\U(1)$ of the product group\footnote{This is a further assumption, and not just a choice of units. For the known fields would also allow $q_L$ to have weight seven, for instance, with the
weights of the other fields multiplied by the same factor; and there could then be colour and weak singlets of hypercharge $\tfrac17$, even in the quotient by $\Z_6$
\citep[\S2.3]{Alonso2025}.} implies $e^{i\alpha}$ acts on a field
of hypercharge $Y$ by $e^{6i\alpha Y}$.

The gauge group of the Standard Model is often written as
$\SU(3)\times\SU(2)\times\U(1)$, the product of the colour group,
the weak group and the hypercharge group, or hypercharge \emph{circle}.
But only the
gauge \emph{algebra}
$\mathfrak{su}(3)\oplus\mathfrak{su}(2)\oplus\mathfrak{u}(1)$ is entirely determined by the spectrum and self-interactions of the gauge bosons.
Thus, going further, can the matter representations tell us which \emph{group} gives rise to this algebra?

Consider the central $\Z_6\subset\SU(3)\times\SU(2)\times\U(1)$
generated by
\begin{equation}\label{eq:Z6gen}
  \zeta=\bigl(\,e^{2\pi i/3}\,\mathbf{1}_3,\;-\mathbf{1}_2,\;e^{i\pi/3}\,\bigr).
\end{equation}
On $q_L$ the three factors of $\zeta$ act by $e^{2\pi i/3}$,
$-1$ and $e^{i\pi/3}$, respectively. So, although each acts
non-trivially, their product acts by
\[
e^{2\pi i/3}e^{i\pi}e^{i\pi/3}=1.
\]
And $\zeta$ acts as the identity on all the other known fields as
well (Table~\ref{table:matter}). So the representations of the known fields allow the gauge group
to be any of:
\begin{equation}\label{eq:fourforms}
  \GSM^\Gamma=\frac{\SU(3)\times\SU(2)\times\U(1)}{\Gamma},
  \qquad \Gamma\in\{1,\Z_2,\Z_3,\Z_6\}.
\end{equation}

Suppose that we had used the product group in all
our perturbative calculations, and subsequently found out that the
gauge group was $\GSM^{\Z_6}$ via other (global) means. We could have left all our
calculations of the local interactions of the known fields just as
they stood.

But suppose we introduced, if only as a test particle, a
colour and weak singlet with the hypercharge of the left-handed
quarks, $\tfrac16$. The third factor of $\zeta$ would multiply
the state of this particle by $e^{i\pi/3}$, and there would now be no compensating phase
from either of the other two factors. So in the quotient, where
$\zeta$ \emph{acts as} the identity, we cannot introduce this particle.

The internal state of a very heavy test particle is just parallel transported along
its worldline. For a closed worldline, the trace of the
holonomy is called a \emph{Wilson line}, and so in the quotient the
Wilson line of our test particle is not admissible. Similarly, an
\emph{'t~Hooft line} is the worldline of a heavy magnetic charge. We
describe such a charge by giving the bundles, with their connections,
on a small sphere that surrounds it. Which 't~Hooft lines we admit
also depends on the global form
\citep{Tong_lines,Aharony_lines,Alonso2025,ACDK2026}.

\subsection{How geometry-first recovers groups}\label{sec:primer}

In the internal spaces, the role of the metric of \S\ref{sec:intro} is played by a Hermitian inner product, and that of the orientation by a complex volume form \citep{Gomes_internal,Gomes_particles}.

Let a complex vector bundle $E\to M$ with fibre $V\cong\C^n$ carry a Hermitian inner product $\langle\cdot,\cdot\rangle$ and, if required, a complex volume form $\epsilon$ (a nowhere-zero unit section of the determinant line $\Lambda^nE$). I will also call $\epsilon$ a \emph{complex orientation} of $E$.

Here I should clarify one point of terminology. An inner product already allows us to compute
volumes: for instance, the parallelepiped spanned by any orthonormal basis $e_1,\ldots,e_n$ of
$E_x$ has unit volume. But by a volume \emph{element} I mean a vector, viz.\
$e_1\wedge\cdots\wedge e_n$, in the one-dimensional vector space $\Lambda^n E_x$. The inner
product implies that this vector has unit norm, but it does not determine \emph{which} unit
vector it is.

In the real case, this is just the familiar distinction between volume and orientation: if we
interchange two of the basis vectors, the volume stays the same, while the orientation is
reversed. In the complex case there is more freedom, since we can also multiply, e.g., $e_1$ by
an arbitrary phase: the basis remains orthonormal, but the volume element is multiplied by this
same phase. More generally, under a change of orthonormal basis, the volume element is
multiplied by the determinant of that change. (Thus if we multiply \emph{each} basis vector by
$e^{i\alpha}$, we multiply the volume element by $e^{in\alpha}$.)

So, in specifying $\epsilon(x)$ we are choosing one out of a whole
circle of possible complex orientations of $E_x$.\footnote{The complex structure already
orients the underlying real space, but it does not pick out one of these phases.}
As we will see in \S\ref{sec:density}, it is the dependence of a field
on just such a choice that is measured by its hypercharge.

The inner product and the volume form define the finite-dimensional group
\begin{equation}\label{eq:autdef}
  G := \Aut(V,\langle\cdot,\cdot\rangle,\epsilon),
\end{equation}
i.e.\ the group of linear maps of the fibre that preserve these structures. If we are given only the Hermitian form, these are all the unitary maps; and since a map $g$ sends
$\epsilon$ to $(\det g)\epsilon$, we must also have $\det g=1$ if $\epsilon$ is to be preserved. Thus
\begin{equation}\label{eq:SUn}
  \Aut(\C^n,\langle\cdot,\cdot\rangle)\simeq\U(n),\qquad
  \Aut(\C^n,\langle\cdot,\cdot\rangle,\epsilon)\simeq\SU(n).
\end{equation}
Note that $G$ acts on a single fibre, whereas the gauge transformations of the theory are
the vertical automorphisms of the whole bundle that preserve these structures, and form an infinite-dimensional group. As to the gauge field, we describe it by endowing
the bundle with a compatible covariant derivative $\nabla$, i.e.\ one for which the Hermitian form, and $\epsilon$ when it is given, are parallel. If we choose a reference derivative $\nabla^0$, we recover the usual gauge potential
\[
  A=\nabla-\nabla^0,
\]
an $\End(E)$-valued one-form on $M$. For compatible $\nabla^0$,
$A$ is skew-adjoint, and traceless whenever both derivatives preserve
$\epsilon$. Locally we use the flat reference derivative for which
an adapted unitary frame is parallel. In such a frame
$\nabla e_i=\sum_j A^j{}_i\,e_j$, with
$e_1\wedge\cdots\wedge e_n=\epsilon$ when $\epsilon$ is given.

The matter fields are sections of bundles constructed from $E$ by
taking duals, tensor products and exterior powers. For instance, if
$E$ is a Hermitian line bundle $L$, whatever phase we use to multiply
the vectors of $L$, we must use its inverse for those of $L^*$ and
its square for those of $L\otimes L$. Thus $L^{\otimes k}$ has
weight $k$, with negative powers denoting powers of the dual, and
the charges are all integral in units of the charge of $L$
\citep{Gomes_particles,Derdzinski}.

For the Standard Model, \citet{Gomes_particles} took as fundamental
three Hermitian bundles, of ranks three, two and one, respectively.
I will denote them by $C_0$ (colour), $W_0$ (weak) and $L_1$
(hypercharge).\footnote{In \citet{Gomes_particles} these were called
$E_3$, $E_2$ and $E_1$. I use a subscript zero here since neither
$C_0$ nor $W_0$ carries hypercharge.} We fix a volume form on $C_0$
and another on $W_0$. There is no relation between the two choices.
So, by \eqref{eq:SUn}, the group of automorphisms of the fibres is
\begin{equation}\label{eq:prod}
  G_{\mathrm{VB}}=\SU(3)\times\SU(2)\times\U(1),
\end{equation}
i.e.\ the case $\Gamma=1$ of \eqref{eq:fourforms}.

Consider again the quark and lepton doublets of \S\ref{sec:labels}. To say that both are weak
doublets could just mean that the weak isospin of each takes its values in \emph{some}
two-dimensional Hermitian space. But if these were two different spaces, then, even though they
would be isomorphic, a prescription for the parallel transport of the weak isospin of the quark
would tell us nothing about that of the lepton. In the geometry-first approach, the weak index of
both fields refers to \emph{one and the same} space, $(W_0)_x$; and so a single covariant
derivative on $W_0$ determines the parallel transport of both. This is precisely analogous to the
case of $F_{ab}$ in \S\ref{sec:intro}.

Similarly, a \emph{colour triplet} has a vector index in $(C_0)_x$, and an
\emph{antitriplet} has a covector index. A \emph{colour singlet}, on the other
hand, is a field that is unaffected by any volume-preserving unitary
transformation of $(C_0)_x$. This will of course be the case if $C_0$ was not
used at all in constructing the bundle of the field, but it will also be the
case if $C_0$ was used only by way of $\Lambda^3 C_0$; and the same goes for
weak singlets. So, in the geometry-first approach, instead of saying that a particle is both a colour and a weak singlet, I will
say that it takes its values in a line bundle.

Finally, for the hypercharge we count the factors of $L_1$, with dual factors
counted negatively. Thus, instead of giving the left-handed quark and lepton the
labels $(\mathbf 3,\mathbf 2,\tfrac16)$ and
$(\mathbf 1,\mathbf 2,-\tfrac12)$, we say that they are sections of
$C_0\otimes W_0\otimes L_1$ and $W_0\otimes L_1^{-3}$, respectively.

Here I should also say something about the notation for the left-handed lepton. It is common to write
it as a column, whose two entries are the neutrino and the electron; and this encourages us to think of two
fields, which are then related by a symmetry. But in the present formalism there is only one
field, i.e.\ a section of $W_0\otimes L_1^{-3}$; and in order to write this section as a column we
must first choose two orthogonal directions in each weak space. The inner product and the volume form
do not single out any such choice. As I will discuss in \S\ref{sec:mixing}, it is the Higgs field that
does so; and it is only relative to this choice that we can say which entry is the electron.

Let us now return to $\zeta$ of \eqref{eq:Z6gen}, which, as we saw, acts trivially
on $C_0\otimes W_0\otimes L_1$. Nonetheless, $\zeta$ acts non-trivially on
\emph{each} of the three factors. So the product group does not act faithfully on
the known matter fields, but it does act faithfully on the three fundamental
fibres, taken together. And it is the automorphisms of the fundamental
fibres that give us the gauge group.

This is why, in earlier versions of \citet{Gomes_particles}, I took
the discovery that the gauge group was one of the quotients to be a
possible refutation of geometry-first. I had been too quick. All that would have
been refuted was the particular choice of three independent bundles
with the structures specified above.

In fact, granted complete freedom in our choice of tensors, we could
recover any compact Lie group whatsoever. For every compact Lie group
$G$ admits a faithful finite-dimensional unitary representation on
some vector space $V$. Since the complexification $G_\C$ is reductive,
a consequence of
Chevalley's theorem presents $G_\C$ as the common stabiliser of finitely many
tensors built from $V$ and $V^*$ \citep[Prop.~3.1]{Deligne1982Hodge}. Since $G_\C$ is not compact, to recover $G$ itself we add a Hermitian form to the list of tensors, and obtain $G = G_\C\cap\U(V)$. Geometry-first is not tied
to Hermitian forms. I include one here because the four candidate groups are compact.
Furthermore, every irreducible representation of $G$ occurs in some tensor power of $V\oplus V^*$, and invariant projectors select the required
subrepresentations.

So we can accommodate any of the four global forms. But the tensors supplied by
Chevalley's theorem may be complicated. I will show in
\S\ref{sec:unified} that we can recover the quotient with just the two
familiar structures of \eqref{eq:SUn}, a Hermitian form and a volume form.

\subsection{A simpler case: one bundle of rank two}\label{sec:ranktwo}

Before we turn to the colour and weak bundles together, it will help to see how a
quotient can arise from a single bundle. So let us leave colour aside. In the construction just described, the weak bundle $W_0$ has rank two and
carries a volume form, and charge is supplied by an independent Hermitian line bundle $L_1$; and so the
automorphisms of the fibres form the group $\SU(2)\times\U(1)$. Here, a field with a single weak index can have any integer charge whatsoever: it could take its values in $W_0$, $W_0\otimes L_1$ or
$W_0\otimes L_1^{-3}$, for instance, and it would then have charge $0$, $1$
or $-3$, respectively, in units of the charge of $L_1$.

Now suppose that we are given only a rank-two Hermitian bundle $W$, without a volume
form, so that the group of automorphisms of a fibre is $\U(2)$. Although $L_1$ is no
longer available, we can still ask what happens to a matter field when every vector
in $W_x$ is multiplied by $e^{i\alpha}$. If the field is thereby multiplied by
$e^{ik\alpha}$, we will say that it has charge $k$. Thus a vector has charge one, a
covector has charge minus one, and an area element, i.e.\ an element of
$\Lambda^2W$, has charge two.

It is no longer possible for a field with an odd number of weak indices to have, for example, charge zero. For a field
of charge zero must have as many vector indices as covector indices, and therefore an
even number of weak indices. More generally, the charge is the
\emph{difference} between the two numbers of indices, and so it has the same parity
as their \emph{sum}.

We can reach the same conclusion in group-theoretic terms. Any unitary map of $W_x$ can
be written as $e^{i\alpha}g$, with $\det g=1$; but in order to do so we must choose a
square root of the determinant of the map, and the other choice of root gives us
$(-e^{i\alpha})(-g)$, i.e.\ the same map. Thus
\be\label{eq:utwo}
 \U(2)\cong\frac{\SU(2)\times\U(1)}{\Z_2},
\ee
where $\Z_2$ is generated by $(-\mathbf 1,-1)$. On a field with $b$ weak indices and charge $k$, this generator acts by $(-1)^{b+k}$. So the representation projects to the quotient if and only if $b$ and
$k$ have the same parity, which is what we found by counting indices.

Note that we still have a line bundle with which to tensor $W$, namely, $\Lambda^2W$.
An area element is unchanged by the unitary maps of $W_x$ that preserve area, and so these maps act on $W\otimes\Lambda^2W$ just as they
do on $W$; but the charge has increased by \emph{two}. So, by taking powers of this line bundle and of
its dual, we can obtain any odd charge. More generally, the action of the area-preserving maps on a field
fixes its charge up to a multiple of two.

In \S\ref{sec:unified} I will reinstate colour, and fix a volume form on the sum of the two
bundles. We will then find that the kernel is $\Z_6$, and that both the colour and the weak
indices must be counted.

\section{One volume form for two bundles}\label{sec:unified}

In \S\ref{sec:primer}, the hypercharge line was independent of the colour and weak bundles,
each of which had its own volume form. In this Section, I will do without this
independent line, and give the colour and weak bundles just one volume form between them; the
question will then be what becomes of hypercharge.

We write $C$ and $W$ for the two Hermitian bundles, now without volume forms of their own, and give their sum the orthogonal direct-sum metric:
\begin{equation}\label{eq:split}
E= C\oplus W,
\qquad
\operatorname{rank}C=3,
\quad
\operatorname{rank}W=2.
\end{equation}
We then fix a unit volume form $\epsilon$ on $E$.

For the time being, I will assume that the splitting is fixed, and that the covariant derivative preserves it. In a frame adapted to the splitting, i.e.\ a frame whose first three vectors span $C$ and whose last two span $W$, a unitary map preserving $C$ and $W$ is block diagonal,
say $g_C\oplus g_W$, with $g_C\in\U(3)$ and $g_W\in\U(2)$.

Now, if $C$ and $W$ each had a fixed volume form, we would
have to require $\det g_C=\det g_W=1$. But the volume form is fixed only on \emph{their sum}, and so we need only require
\begin{equation}\label{eq:detcond}
  \det g_C\,\det g_W=1.
\end{equation}
Hence, for a fixed splitting:
\begingroup\small
\begin{equation}\label{eq:residual}
  \Aut(E_x,\langle\cdot,\cdot\rangle_x,\epsilon_x,\,C_x\oplus W_x)
  \;=\;S(\U(3)\times\U(2))
  \;:=\;\{(g_C,g_W)\in\U(3)\times\U(2)\;:\;\det g_C\,\det g_W=1\}.
\end{equation}
\endgroup

So we have dispensed with the third bundle. But we can still change
the phase of a volume element in $C$, as long as we change that of a
volume element in $W$ by the inverse phase; and, as I will now show, this is precisely the
freedom that was previously attributed to the hypercharge bundle.

The Lie algebra of $S(\U(3)\times\U(2))$ is
\be
 \mathfrak h
 =
 \left\{
 (\xi,\eta)\in\mathfrak u(3)\oplus\mathfrak u(2):
 \operatorname{tr}\xi+\operatorname{tr}\eta=0
 \right\}.
\ee
Every $(\xi,\eta)\in\mathfrak h$ has a unique decomposition
\be\label{eq:p_alg}
 (\xi,\eta)
 =
 (\xi_0,\eta_0)+\alpha(-2i\mathbf 1_3,3i\mathbf 1_2),
\ee
where $\xi_0\in\mathfrak{su}(3)$, $\eta_0\in\mathfrak{su}(2)$, and
\be
 \alpha=\frac{\operatorname{tr}\eta}{6i}
  =-\frac{\operatorname{tr}\xi}{6i}\in\mathbb R.
\ee
It is worth noting that the generator of the remaining summand can be expressed
in terms of the very projectors that specify our splitting. For let us put
\begin{equation}\label{eq:vev}
T=2P_C-3P_W,\qquad T\sim\operatorname{diag}(2,2,2,-3,-3),
\end{equation}
where $P_C$ and $P_W$ are the orthogonal projectors onto the two summands, and the matrix is written in a frame adapted to $E=C\oplus W$.
Then the generator is
\be\label{eq:T}
 (-2i\mathbf 1_3,3i\mathbf 1_2)=-iT.
\ee
It follows that
\be
 \mathfrak h
 \cong
 \mathfrak{su}(3)\oplus\mathfrak{su}(2)\oplus\mathfrak u(1).
\ee

Thus $S(\U(3)\times\U(2))$ has the Standard Model Lie algebra, of dimension $8+3+1=12$, and the last summand generates just those inverse changes of phase that I described above. To determine the global form of this group, consider the homomorphism suggested by \eqref{eq:p_alg}:
\be\label{eq:themap}
 \begin{aligned}
 p:\SU(3)\times\SU(2)\times\U(1)
   &\longrightarrow S(\U(3)\times\U(2)),\\
 (g_3,g_2,e^{i\alpha})
   &\longmapsto e^{-i\alpha T}(g_3\oplus g_2)\\
   &=\bigl(e^{-2i\alpha}g_3,\ e^{3i\alpha}g_2\bigr).
 \end{aligned}
\ee
This is a homomorphism, since the scalar phases commute with $g_3$ and $g_2$ and their determinants cancel. To see that it is onto, suppose
we are given $(g_C,g_W)$ with $\det g_C\det g_W=1$. This time we
have to take a \emph{sixth} root. For, choosing $e^{i\alpha}$ so that
$e^{6i\alpha}=\det g_W$, both $g_3=e^{2i\alpha}g_C$ and
$g_2=e^{-3i\alpha}g_W$ have determinant one. The six choices give
six preimages of $(g_C,g_W)$. In particular, the preimages of the
identity form the kernel
\be
 \ker p
 =\left\{
 \bigl(e^{2\pi ik/3}\mathbf 1_3,(-1)^k\mathbf 1_2,e^{i\pi k/3}\bigr):
 k=0,\ldots,5
 \right\}
 =\langle\zeta\rangle\cong\Z_6,
\ee
with $\zeta$ as in \eqref{eq:Z6gen}. So, by the first isomorphism
theorem, we obtain the familiar result \citep{Hucks,Agricola1998,BaezHuerta}
\be\label{eq:iso}
 S(\U(3)\times\U(2))
 \cong
 \frac{\SU(3)\times\SU(2)\times\U(1)}{\Z_6}
 =\GSM^{\Z_6}.
\ee

The corresponding relation between the bundles is particularly simple.
The splitting gives
\be
 \Lambda^5E\cong\Lambda^3C\otimes\Lambda^2W,
\ee
and $\epsilon$ trivialises the line on the right. That is: to each unit volume element of
$C_x$ there corresponds a unique unit volume element of $W_x$, such that the tensor
product of the two is $\epsilon_x$. This identifies $\Lambda^2W$ with $(\Lambda^3C)^*$; and in what follows I
will refer to this identification as \emph{pairing the determinant lines}.

\citet{HerreraQuinteroVelez2019} give a calculation that is very similar to the one leading
from \eqref{eq:detcond} to \eqref{eq:iso}. But there is an important physical difference:
for these authors, $\epsilon$ is the vacuum value of a Higgs field, which takes its values in
$\Lambda^3C\otimes\Lambda^2W$. Thus they gauge the larger group $\U(2)\times\U(3)$, and in order to cancel the anomalies of this larger group, they introduce a second set of
sixteen fermions. Here $\epsilon$ is fixed from the start, so that the group is
$S(\U(3)\times\U(2))$ and one set suffices.\footnote{In our notation, the internal space of
each additional fermion is that of its counterpart tensored with $(\Lambda^5E)^{-1}$ (compare
their Tables 4 and 6). For instance, the original left-handed lepton takes values in
$W^*\otimes\Lambda^5E$, and so  its counterpart is in $W^*$. Therefore  the two respond differently to a change in the phase of $\epsilon$, even if, once $\epsilon$ is fixed, they have the same quantum numbers.\label{fn:HQV}}
Before them, \citet{Agricola1998} had already identified the Standard Model group with
$S(\U(3)\times\U(2))$, and had worked out the congruences that the charges must satisfy.

There are now two questions that we can ask about the hypercharge of a field. First, if we
know only the colour and weak representations of the field---e.g.\ that it is a colour triplet
and a weak doublet---how much do we thereby know about its hypercharge? And second, do we know
any more if we are told in which bundle the field takes its values, e.g.\ in $C\otimes W$?

To answer the first question, for arbitrary colour and weak representations, we need only
work out how $\zeta$ acts on the field, since the representation projects to the quotient if and
only if this action is trivial.
The colour factor $\omega\mathbf 1_3$, with $\omega=e^{2\pi i/3}$,
is a scalar
transformation of $C$ with unit determinant, and the cube roots of unity
are the only scalars with this property. The colour factor multiplies each colour index
by $\omega$ and each dual colour index by $\omega^{-1}$, so it acts on a
field by $\omega^t$, where $t\in\Z/3\Z$ is the net number of colour
indices modulo three. Similarly, $-\mathbf 1_2$ is the only non-trivial
scalar transformation of $W$ with unit determinant. So it acts by $(-1)^d$, where
$d\in\Z/2\Z$ is the number of weak indices, upper or lower, modulo two.\footnote{In
representation-theoretic terms, $t$ is the triality of the colour
representation, and $d=1$ exactly when the weak isospin is
half-integral.} Including the contribution of the hypercharge, we find that $\zeta$ acts by the phase
\begin{equation*}
  e^{\,2i\pi t/3}\,(-1)^{d}\,e^{2\pi i Y}\;=\;\exp\!\Big[2\pi i\Big(\tfrac{t}{3}+\tfrac{d}{2}+Y\Big)\Big],
\end{equation*}
which is unity if and only if
\begin{equation}\label{eq:locking}
  \frac{t}{3}+\frac{d}{2}+Y\in\Z.
\end{equation}
 I will call \eqref{eq:locking} the \emph{projection condition}.

In Table~\ref{table:matter} we check this condition for each of the matter fields of the Standard Model,
in the left-handed conventions of \S\ref{sec:labels}.
\begin{table}[htbp]
\centering\small
\renewcommand{\arraystretch}{1.25}
\begin{tabular}{@{}llll@{}}
\toprule
field & internal tensor bundle & $(\mathbf r_3,\mathbf r_2,Y)$ & $t/3+d/2+Y$\\
\midrule
$q_L$ & $C\otimes W$ & $(\mathbf3,\mathbf2,\tfrac16)$ & $1$\\
$u^c$ & $\Lambda^2C$ & $(\bar{\mathbf3},\mathbf1,-\tfrac23)$ & $0$\\
$d^c$ & $C^*$ & $(\bar{\mathbf3},\mathbf1,\tfrac13)$ & $1$\\
$\ell_L$ & $W^*$ & $(\mathbf1,\mathbf2,-\tfrac12)$ & $0$\\
$e^c$ & $\Lambda^2W$ & $(\mathbf1,\mathbf1,1)$ & $1$\\
$h$ & $W$ & $(\mathbf1,\mathbf2,\tfrac12)$ & $1$\\
\bottomrule
\end{tabular}
\caption{The observed hypercharges satisfy the projection condition.
Here $t=1$ for $C\otimes W$ and $t=2$ for $\Lambda^2C$ and $C^*$, while
$d=1$ for $C\otimes W$, $W^*$, and $W$; all other values of $t$ and $d$
vanish. Spinor and generation factors are suppressed. The second column is a hypothesis about how the matter bundles are constructed, and is not determined by the quantum numbers in the third column (Appendix~\ref{sec:assignments}).}
\label{table:matter}
\end{table}
The condition would be violated if we set the hypercharge of $q_L$ to zero, for instance, but not if we added an integer to it.

\subsection{Hypercharge and the tensor arithmetic}\label{sec:weight}
We can now answer the second question. As presented, Table~\ref{table:matter} contains some
redundancy. For example, once we say that the left-handed quark takes its values in $C\otimes W$, we
need not add that it is a colour triplet and a weak doublet. I will now show that its hypercharge is
also redundant: that is, the hypercharges in the third column are determined by the bundles in the second.

First, we need the hypercharges of the vectors of $C$ and of $W$ themselves. By the convention of
\S\ref{sec:labels}, $e^{i\alpha}$ multiplies a field of hypercharge $Y$ by $e^{6i\alpha Y}$; and by
\eqref{eq:themap}, it multiplies the vectors of $C$ by $e^{-2i\alpha}$ and those of $W$ by
$e^{3i\alpha}$. Comparing the exponents, we obtain $Y=-\tfrac13$ for $C$, and $Y=\tfrac12$ for $W$.\footnote{In other words, the hypercharge operator is $-T/6$,
the usual Georgi--Glashow generator \citep{BaezHuerta}.}

Second, since the phases of the factors of a tensor product multiply, their hypercharges add. That is: each
colour index of a tensor contributes $-\tfrac13$ to its hypercharge, and each weak index contributes
$\tfrac12$ (and an index of $C^*$ or of $W^*$ makes the opposite contribution). For example, the left-handed
quark $q_L$ is a section of $C\otimes W$, and so it has one index of each kind and
$Y=-\tfrac13+\tfrac12=\tfrac16$; whereas the up antiquark $u^c$ is a section of $\Lambda^2C$, and so it has two
colour indices and $Y=-\tfrac23$.

In general, for a tensor with $a$ net colour indices and $b$ net weak
indices, dual indices being counted negatively, we have
\be\label{eq:Yarith}
 Y=-\frac{a}{3}+\frac{b}{2}.
\ee
The projection condition \eqref{eq:locking} follows immediately. Recall
that $t$ is the remainder of $a$ on division by three, and that $d$ is the
remainder of $b$ on division by two. So, up to an integer,
\be
 \frac{t}{3}+\frac{d}{2}+Y
 \equiv
 \frac{a}{3}+\frac{b}{2}
 -\frac{a}{3}+\frac{b}{2}
 =
 b,
\ee
which is itself an integer.

Conversely, suppose we are given a colour representation, a weak
representation and a hypercharge $Y$ that together satisfy the projection
condition. We first choose any
tensor bundle with the given colour and weak representations. Its hypercharge $Y_0$ also satisfies the projection
condition, with the same $t$ and $d$, and so $Y-Y_0$ is an integer. Now, the line bundle
\[
L:=\Lambda^2W\cong(\Lambda^3C)^{-1}
\]
has hypercharge one, and tensoring with $L$ does not change the colour or
weak representation. So we obtain the hypercharge $Y$ by tensoring
$Y-Y_0$ times with $L$.

Consider again the up and down antiquarks, to which we have assigned the bundles
$\Lambda^2C$ and $C^*$, respectively. To see where the difference
of one unit of hypercharge comes in, recall that in three
dimensions we have the canonical identification
\[
 \Lambda^2C\cong C^*\otimes\Lambda^3C,\qquad
 u\wedge v\longmapsto\bigl[w\mapsto u\wedge v\wedge w\bigr].
\]
Had we fixed a volume form on $C$, we could have ignored the factor
$\Lambda^3C$. But here $\Lambda^3C\cong L^{-1}$, and so the bundles of $u^c$ and $d^c$ differ by one factor of
$L^{-1}$: this is why the hypercharge of $u^c$ is $\tfrac13-1=-\tfrac23$.

\subsection{What the quotient tracks}\label{sec:tracks}
We have now seen two ways of fixing volume forms: either each bundle has a volume form of its
own (\S\ref{sec:primer}), or there is just one volume form, on the sum of the two. But there are
also two intermediate cases, in which we retain one of the two original volume forms and drop the
other. The bundle that has lost its volume form then recovers its full unitary group, and its
complex orientation can be used for hypercharge. And since
$\U(n)\cong(\SU(n)\times\U(1))/\Z_n$, as we saw in \S\ref{sec:ranktwo} for $n=2$, hypercharge is already related
to one of the two non-abelian centres.
\begin{table}[htbp]
\centering\small
\renewcommand{\arraystretch}{1.25}
\begin{tabularx}{\textwidth}{@{}c X l l@{}}
\toprule
$\Gamma$ & volume-form structure & hypercharge line & gauge group\\
\midrule
$1$ & separate forms on $C_0,W_0$ & independent $L_1$ & $\SU(3)\times\SU(2)\times\U(1)$\\
$\Z_2$ & on $C$ only & $\Lambda^2W$ & $\SU(3)\times\U(2)$\\
$\Z_3$ & on $W$ only & $\Lambda^3C$ & $\U(3)\times\SU(2)$\\
$\Z_6$ & on $C\oplus W$ only & $L=\Lambda^2W$ & $S(\U(3)\times\U(2))$\\
\bottomrule
\end{tabularx}
\caption{The four choices of structure for the fibres.
In the final row, $L\cong(\Lambda^3C)^{-1}$. Each gauge group is
isomorphic to the corresponding $\GSM^\Gamma$.}
\label{table}
\end{table}

\noindent The third column of Table~\ref{table} tells us where hypercharge comes from in each case. It is
only in the first row that we need the independent line $L_1$. In the second and third rows, one of
the two bundles has no volume form, and we can use its determinant line. And in the last row we can
use either determinant line, since the volume form on the sum identifies each of them with the dual
of the other. These are precisely the four groups of
\citet{Hucks} \citep[see also][]{Tong_lines}.

\section{Hypercharge and complex orientation}\label{sec:density}

What does the number $Y$ measure? In the last row of Table~\ref{table}, we fix the
complex orientation $\epsilon$ of $E$. But we do not fix its factorisation at each point $x$ into $\epsilon_C\otimes\epsilon_W$, with $\epsilon_C$ a unit element
of $\Lambda^3C_x$ and $\epsilon_W$ a unit element of $\Lambda^2W_x$. So we may
change the complex orientations of $C$ and $W$ by inverse phases,
\be\label{eq:relativephase}
 (\epsilon_C,\epsilon_W)\longmapsto
 (\lambda^{-1}\epsilon_C,\lambda\epsilon_W),\qquad \lambda\in\U(1),
\ee
and leave that of $E$ unchanged. To effect this change, let us vary $\alpha$ in
$e^{-i\alpha T}$ of \eqref{eq:themap}, starting at $\alpha=0$. The
phases of $\epsilon_C$ and $\epsilon_W$ then change by $-6\alpha$
and $6\alpha$, respectively, i.e.\ $\lambda=e^{6i\alpha}$. And the
phase of a field of hypercharge $Y$ changes by $6\alpha Y$.

Thus the change in the phase of the field, measured in units of the change in the phase of
$\epsilon_W$, is just $Y$ (or $-Y$, if we use $\epsilon_C$ instead). In this respect, hypercharge is rather
like the weight of a tensor density on spacetime, which also tells us how an object depends on the
choice of a volume element.\footnote{When $Y$ is
fractional, the phase $\lambda$ does not by itself determine the phase of
the field, since $\lambda$ has several roots. In
Appendix~\ref{sec:quantity} I explain why this ambiguity is harmless.}

\subsection{The four global forms}\label{sec:forms}

Until now, I have discussed only the last row of Table~\ref{table}. The
same interpretation applies to the $\Z_2$ row, except that the complex
orientation of $C$ is now fixed, and hypercharge
measures the dependence of a field on the complex orientation of $W$ alone. In the $\Z_3$ row the complex orientation of $W$ is fixed, and hypercharge measures
the dependence on that of $C$ alone. Thus it is only for $\Z_6$ that both orientations are left free and just their product is fixed; whereas for $\Gamma=1$
both are fixed, and hypercharge comes from the independent line $L_1$.

The right-handed electron $e_R$, i.e.\ the conjugate of the field $e^c$ of Table~\ref{table:matter}, provides a good illustration of
the difference between the rows. In order to compare hypercharges between the rows, we first need, for each row, a covering map from
the product group. Keeping the convention that $z\in\U(1)$ acts as $z^{6Y}$, we take, in the $\Z_2$ row, the
covering map $(g_3,g_2,z)\mapsto(g_3,zg_2)$, whose kernel is
$\langle\zeta^3\rangle$. In the $\Z_3$ row, we take
$(g_3,g_2,z)\mapsto(zg_3,g_2)$, whose kernel is $\langle\zeta^2\rangle$.
Together with \eqref{eq:themap}, these maps fix the determinant weights
and give
\be\label{eq:electronlines}
\begin{array}{c|c|c|c}
\Gamma & \text{hypercharge line} & Y(\text{hypercharge line}) & \text{bundle for }e_R\\ \hline
1 & L_1 & 1/6 & L_1^{-6}\\
\Z_2 & \Lambda^2W & 1/3 & (\Lambda^2W)^{-3}\\
\Z_3 & \Lambda^3C & 1/2 & (\Lambda^3C)^{-2}\\
\Z_6 & L=\Lambda^2W & 1 & L^{-1}\cong\Lambda^3C.
\end{array}
\ee
We can now return to the first question of \S\ref{sec:intro}: what has the right-handed electron to do
with colour? In the last row of \eqref{eq:electronlines}, it takes its values in $\Lambda^3C$. That is,
if we set aside its spinor index, the right-handed electron \emph{is} a volume form on the colour
bundle; though, unlike $\epsilon$, it need not have unit norm, and it may vanish. (Similarly, its
conjugate $e^c$ is a volume form on the weak bundle.)

Of course, the right-handed electron is still a colour singlet: for a colour singlet is a field that is unchanged by the
unitary maps of $C_x$ that preserve volume, and these are just the unitary maps that leave a volume form unchanged. But a volume form does change if we change the
complex orientation of $C$, and this is why the right-handed electron has hypercharge. So, whereas the
three entries in the label $(\mathbf 1,\mathbf 1,-1)$ of the right-handed electron are independent of each
other, here all three follow from the fact that the right-handed electron is a volume form on the colour
bundle.

In the other three rows, the line of the right-handed electron is the inverse of a higher power of the
hypercharge line. Even there, as we will see in \S\ref{sec:primitive}, it is the determinant line of a
colour bundle, but this colour bundle is itself constructed from other bundles. Only in the $\Z_6$ row is it the determinant line of the
fundamental colour bundle.

\subsection{Charge quantisation}\label{sec:quantisation}

By charge quantisation I mean that all charges are integer
multiples of a single unit. \citet{Dirac1931} showed that the
existence of a magnetic monopole would suffice for charge
quantisation. In the symmetry-first account we usually obtain
it simply by taking the abelian factor to be $\U(1)$ and not $\R$.
For $\R$ has a representation for every real charge $r$, whereas if $e^{i\alpha}$ acts on a field by $e^{ir\alpha}$, then $\alpha=0$
and $\alpha=2\pi$ must have the same action, i.e.\ $r\in\Z$.

In the geometry-first account, charges are quantised because matter
fields are tensors. In the first row of Table~\ref{table} this is
immediate, since $L_1^k$ has $k$ times the hypercharge of $L_1$. In the last row, colour and weak indices contribute to hypercharge separately. A tensor has a whole number
of indices of each kind, but we must also make sure that the two contributions are commensurable.

The volume form takes care of this. An abelian factor of the gauge group commutes with all
the special-unitary transformations of $C$ and of $W$, and so, by
Schur's lemma, it multiplies all the vectors of $C$ by one phase and
all the vectors of $W$ by another, say $e^{ip\alpha}$ and
$e^{iq\alpha}$, for some real numbers $p$ and $q$.
A tensor with $a$ net colour indices and $b$ net weak indices is then
multiplied by $e^{i(ap+bq)\alpha}$, so that each colour index
contributes $p$ and each weak index contributes $q$. Now, the shared
volume form $\epsilon$ has three colour indices and two weak indices, and so it is
preserved just when $3p+2q=0$. Hence, up to a choice of unit, $p=-2$ and
$q=3$. With our convention that $\Lambda^2W$ has hypercharge one,
every hypercharge is then an integer multiple of $\tfrac16$, as in
\eqref{eq:Yarith}. In the $\Z_2$ and $\Z_3$ rows the volume form on $C$ or on $W$
requires $p=0$ or $q=0$, respectively, and only one kind of index contributes.

Could some other tensor have given us $p=1$ and $q=\sqrt2$? If this tensor has $m$ net colour indices and $n$ net weak
indices,\footnote{If the tensor is a sum of terms with different pairs $(m,n)$, then the condition below must be imposed on each term, since the phase transformations act separately on each.} it is preserved just when
\be\label{eq:commensurable}
 mp+nq=0.
\ee
Since $m$ and $n$ are integers, for $p=1$ and $q=\sqrt2$ this requires
$m=n=0$. But a tensor with $m=n=0$ is preserved by \emph{all} the
phase transformations of $C$ and of $W$. So we would be left with two independent circles, with integer charges $a$ and $b$. In sum, whichever tensors we use, if they
leave us with a single abelian factor, then its charges are integer multiples of a single unit.

I should emphasise that this argument does not depend on the Hermitian forms. If we did without them, the vectors of $C$, $W$ or $L_1$ could be multiplied by any non-zero complex number, $z$,
and so the group of automorphisms would not be compact. Now, the group of non-zero complex numbers has a representation, $z\mapsto|z|^r$, for every real number $r$. But a
tensor has a whole number of indices of each kind, and so it can be multiplied only by \emph{integer} powers of such numbers. Moreover, the
condition \eqref{eq:commensurable} would still be imposed by the tensors that we fix. So, in geometry-first, charges are quantised because matter fields are
tensors, and we do not have to assume that the group is compact \citep{Gomes_particles}. 

\subsection{The induced connection}\label{sec:connection}

Since we have dispensed with the independent line, we should say where to find the hypercharge gauge field. Over an open set
$U\subset M$ we choose a unitary frame $(e_1,\ldots,e_5)$ of $E$ adapted to
the splitting, so that $e_1,e_2,e_3$ span $C$ and $e_4,e_5$ span $W$, and
normalised, by a change of phase of $e_1$, so that
$e_1\wedge\cdots\wedge e_5=\epsilon$. As in \S\ref{sec:primer}, $\nabla e_i=\sum_jA^j{}_i\,e_j$
defines $A$, a matrix of one-forms on $U$. If $\nabla$ preserves the
splitting, $A$ is block diagonal, with blocks $A_C$ and $A_W$. By the Leibniz rule, and because a wedge product with a repeated frame vector vanishes, we then have
\be
 \nabla(e_1\wedge e_2\wedge e_3)=\Tr A_C\,e_1\wedge e_2\wedge e_3,
 \qquad
 \nabla(e_4\wedge e_5)=\Tr A_W\,e_4\wedge e_5.
\ee
Thus each trace gives the connection one-form on the corresponding
determinant line. Wedging the two frames gives $\epsilon$, so
$\nabla\epsilon=(\Tr A_C+\Tr A_W)\,\epsilon$. Preserving $\epsilon$
therefore requires $\Tr A_C+\Tr A_W=0$. For $L=\Lambda^2W$ we obtain
\be\label{eq:detconnection}
 a_L=\Tr A_W=-\Tr A_C,
 \qquad
 A_C=\mathring A_C-\frac13a_L\mathbf1_3,
 \quad A_W=\mathring A_W+\frac12a_L\mathbf1_2,
\ee
where $a_L$ is the connection one-form of $L$ relative to the frame
$e_4\wedge e_5$, and $\mathring A_C$ and $\mathring A_W$ are the traceless
parts of the blocks. Just as
in the case of hypercharge in \eqref{eq:Yarith}, we can read off the
coefficient of $a_L$ in a matter bundle by counting its indices. We get $Y$ once again,
and hence the term $Ya_L$ in the covariant derivative. Of course, we are still free to vary $a_L$, but not without also varying the connections on $C$ and $W$.

\subsection{When the connection does not preserve the splitting}\label{sec:mixing}

I now turn to the second question of \S\ref{sec:intro}, about parallel transporting a left-handed electron
around a closed loop. For this question to make sense, we must first say what it is for a lepton to be an
electron at a given point. Wherever the Higgs field $h$ does not vanish, it picks out a line in $W_x$:
namely, the line $N_x$ spanned by $h(x)$. Using the Hermitian inner product, we then obtain a second line,
$N_x^\perp$, and so a splitting
\be\label{eq:higgssplit}
 W=N\oplus N^\perp.
\ee
Now consider the left-handed lepton, which in the last row of Table~\ref{table} is a single section $\ell_L$ of $W^*$. The splitting of $W$ induces a splitting of $W^*$,
\be
 W^*=N^*\oplus(N^\perp)^*,
\ee
where the covectors in $N^*$ vanish on $N^\perp$ and those in $(N^\perp)^*$ vanish on $N$.
We call the orthogonal projection of $\ell_L$ onto $N^*$ the left-handed neutrino,
and its projection onto $(N^\perp)^*$ the left-handed electron.\footnote{The electric charge is $T_3+Y$, which on $W$ is
zero along the Higgs and one along $N^\perp$. On $W^*$ it is
therefore zero and minus one, respectively. In \citet{Gomes_particles}, the lepton takes its values instead in the tensor product of $W$ with a line
bundle, and the electron is the projection onto the Higgs line. To pass from one description to the other,
we can use the identification
$W^*\cong W\otimes(\Lambda^2W)^{-1}$, $\eta(w,\cdot)\leftrightarrow w\otimes\eta$; this exchanges the two
lines, since $\eta(h,\cdot)$ vanishes on $h$.}

In this way the Higgs also relates the two electrons. Since
$\Lambda^2W\cong N\otimes N^\perp$, we can use the unit vector $h/\|h\|$ of $N$ to identify
$(N^\perp)^*$ with $(\Lambda^2W)^{-1}$, which is the line in which
we found the right-handed electron.\footnote{However, parallel transport does not in general respect this identification. For the component of
$\nabla(h/\|h\|)$ along $N$ is, up to a factor, the $Z$ field, and the left- and right-handed electrons
couple differently to this field.}

\begin{figure}[htbp]
\centering
\begin{tikzpicture}[>=stealth,font=\small]
\newcommand{\higgscross}[1]{%
  \draw[thick] (#1:-0.85) -- (#1:0.85);
  \draw[thick,dashed] (#1+90:-0.85) -- (#1+90:0.85);}
\begin{scope}[shift={(0,0)}]
  \draw[thick] (0,0) ellipse (1.05 and 0.72);
  \draw[->,thick] (0.02,0.72) -- (0.08,0.72);
  \fill (-1.05,0) circle (1.6pt) node[left] {$x$};
  \fill (-0.35,0.679) circle (1.6pt) node[above] {$y$};
  \fill (0.90,0.371) circle (1.6pt) node[above right] {$z$};
  \node at (0,-1.55) {(a)};
\end{scope}
\begin{scope}[shift={(3.1,0)}]
  \higgscross{0}
  \draw[->,line width=1.6pt] (0,0) -- (0,1.0);
  \node[right] at (0.02,1.08) {$\ell_L$};
  \node[below] at (0.72,0) {$N^*$};
  \node[left] at (0,-0.62) {$(N^\perp)^*$};
  \node at (0,-1.2) {$x$};
\end{scope}
\begin{scope}[shift={(5.35,0)}]
  \higgscross{-13}
  \draw[->,line width=1.6pt] (0,0) -- (0,1.0);
  \node at (0,-1.2) {$y$};
\end{scope}
\begin{scope}[shift={(7.6,0)}]
  \higgscross{-26}
  \draw[->,line width=1.6pt] (0,0) -- (0,1.0);
  \node at (0,-1.2) {$z$};
\end{scope}
\begin{scope}[shift={(9.85,0)}]
  \higgscross{-40}
  \draw[->,line width=1.6pt] (0,0) -- (0,1.0);
  \node at (0,-1.2) {$x$ again};
\end{scope}
\node at (6.475,-1.55) {(b)};
\begin{scope}[shift={(13.0,0)}]
  \higgscross{0}
  \draw[->,line width=1.6pt] (0,0) -- (130:1.0);
  \draw[densely dotted,thick] (130:1.0) -- (-0.643,0);
  \draw[densely dotted,thick] (130:1.0) -- (0,0.766);
  \node[above left] at (130:0.95) {$\ell_L$};
  \node[below] at (-0.643,0) {$\nu_L$};
  \node[right] at (0,0.766) {$e_L$};
  \node at (0,-1.55) {(c)};
\end{scope}
\end{tikzpicture}
\caption{Parallel transport of a lepton around a closed loop. (a)~The loop starts and ends at $x$. (b)~The dual weak space $W^*$, in which the lepton takes its values, at successive points of the loop. (Two real
dimensions are drawn in place of two complex ones.) The solid line is $N^*$, i.e.\ the line of the neutrino,
and the dashed line is $(N^\perp)^*$, i.e.\ the line of the electron. We draw each space so that the
parallel-transported covector $\ell_L$ keeps the same direction on the page. The lepton starts as an electron, but the two lines turn relative to it. (c)~The last space of (b) is the same as the first, namely $W_x^*$, and here we have redrawn it with the two lines in their
original position. The covector that comes back has a projection $\nu_L$ onto $N^*$ as well as a projection $e_L$ onto $(N^\perp)^*$.}
\label{fig:loop}
\end{figure}
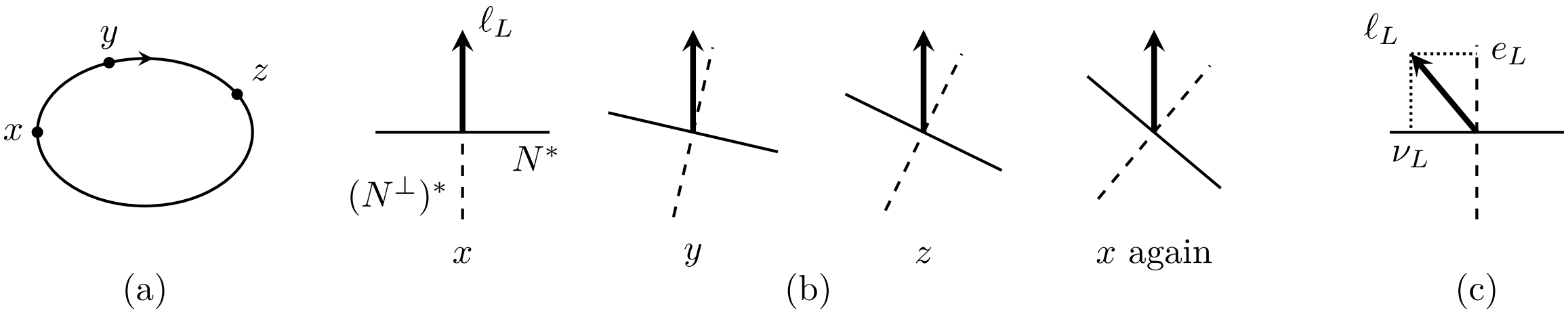

Now, we never required the covariant derivative to preserve the
splitting \eqref{eq:higgssplit}. Indeed, $\nabla h$ will in general have a
component along $N^\perp$. (The parts of the connection that take one line into the other are just the $W^\pm$ fields.) So suppose that
the lepton starts out as an electron, i.e.\ that at $x$ it is a covector in $(N_x^\perp)^*$, and therefore
annihilates $h(x)$; and suppose that we parallel transport it around a closed loop. If $N$ is not parallel
along the loop, then the covector that comes back need not annihilate $h(x)$. That is, the electron can come back as a mixture of electron
and neutrino \citep{Gomes_particles}, as illustrated in Figure~\ref{fig:loop}.\footnote{Note that $\nabla h\neq0$ is not sufficient for this, since $h$ may change only in phase or in norm, in which
case the line $N$ does not change. It is also possible that the holonomy of the whole loop preserves $N_x$,
even though $N$ is not parallel along the loop.}

In the symmetry-first presentation we say that the Higgs breaks the
electroweak group to the $\U(1)$ of electromagnetism. This $\U(1)$ fixes
the Higgs, and so preserves both lines, and we have to attribute the mixing to the
broken generators, which are often completely omitted in the effective theory, with its $\U(1)$ symmetry. In geometrical terms, there are two operations involved: we project, in order to pick out the electron
component of the lepton, and we parallel transport, in order to compare the lepton at different points. And
these two operations need not commute.

At this point, one might object that the two operations \emph{must} commute, since parallel transport preserves
the inner product. And indeed, if we parallel transport both the covector and $h(x)$ around the loop, the
transported covector will annihilate the transported vector. But whether the lepton is an electron at the end
of the loop depends on the value of the Higgs field there, and this value is just $h(x)$; whereas the vector
obtained by parallel transporting $h(x)$ around the loop need not even be proportional to $h(x)$.\footnote{I should stress that I am here talking only about parallel transport. Whether an electron actually turns into a neutrino is a question about the dynamics, including that of the $W^\pm$ field.}

This argument does not extend to the mixing of colour and weak indices. For I took the splitting
$E=C\oplus W$ to be, like $\epsilon$, part of the fixed geometrical structure of the fibres, and therefore
required $\nabla$ to preserve it. If I had required $\nabla$ to preserve only the Hermitian form and
$\epsilon$, then $A$ could also have had off-diagonal blocks, mapping $C$ to $W$ and $W$ to $C$; and in that
case, a down antiquark, with values in $C^*$, could have come back as a mixture of down antiquark and lepton,
with values in $C^*\oplus W^*=E^*$.

\section{What is explained by this construction}\label{sec:empirical}

One might react to the calculation of \S\ref{sec:weight} as follows: it is all very well that, once the
determinant lines have been paired, we can explain why all the known matter fields satisfy
\eqref{eq:locking}; but what explains the pairing of the determinant lines? And if my only reason for pairing
them was that all the known matter fields satisfy \eqref{eq:locking}, the explanation would indeed seem to be a
rather poor one.

There are two things to be explained here: why all the known matter fields satisfy
\eqref{eq:locking}, and why the determinant lines are paired. I will argue that we can explain both. The pairing explains why the condition holds for \emph{any}
matter field that there could be, and so in particular for the known ones. And the pairing is itself required, both by the coupling of the up quark to the
Higgs and by the cancellation of the mixed anomaly. As to the first, let us take an example from the literature. Suppose we had shown, for each of the forces with which we are acquainted, that it conserves energy. We could
still ask why \emph{all} of these forces conserve energy, and going through the same calculations again would
hardly answer this question.
But suppose that energy conservation is a constraint on any
force that there could have been. We then have an answer which
would apply equally well to a force of which we were as yet quite
ignorant \citep{Lange2011}. This is what \citet{Lange2016} calls an
\emph{explanation by constraint}.

Let us try to violate \eqref{eq:locking} for just one matter field,
by changing its hypercharge while leaving its colour and weak
representations alone.

In the first row of Table~\ref{table} we need only tensor the bundle of that field with $L_1$. This increases the hypercharge of the field by $\tfrac16$
and violates the projection condition \eqref{eq:locking} \citep{Hucks,BaezHuerta}. In the
last row the corresponding operation is tensoring with $L$, and we can
change the hypercharge only by an integer (\S\ref{sec:weight}). So the projection condition holds whatever tensor type we choose, and to see this we did not have to invoke a single field equation.

In this way the maximal quotient, i.e.\ the quotient by the whole of $\Z_6$, requires of every possible matter field
what we find to be true of every matter field that is actually known \citep{Hucks,Tong_lines}. Thus further matter fields, had there been any, would also have satisfied the projection condition, just as a
further force would still have conserved energy. By contrast, in the product theory, whether a matter field
satisfies the condition depends on how many factors of $L_1$ are used in its bundle. We can of course check that
this number is the right one for each of the known fields; but that it is the right one for all of them is
then a coincidence, unless we impose a further restriction on how the matter bundles are constructed (\S\ref{sec:primitive}).\footnote{Of course, we cannot argue in the opposite direction, and conclude that the gauge group
is the quotient by $\Z_6$ from the fact that every known matter field
satisfies the projection condition. For the other three groups admit all
the known matter fields as well \citep{Tong_lines,Alonso2025}; they differ in also admitting others, as yet unobserved, that violate the
condition.}

There are, moreover, other reasons why the charges might be related.
For one generation with the observed non-abelian representations,
cancellation of the local gauge and mixed gauge--gravitational
anomalies gives the observed hypercharge
ratios, up to overall normalisation and interchange of $u^c$ and $d^c$,
provided $q_L$ has non-zero hypercharge and we do not add further
hypercharged fermions \citep{GengMarshak,MinahanRamondWarner,LohitsiriTong}.

But we should distinguish these two conditions. The cancellation of anomalies constrains the
whole \emph{collection} of fermions, whereas the projection condition \eqref{eq:locking} applies to each
field separately. For example, suppose we add a left-handed
fermion of hypercharge $\tfrac16$ that takes its values in a line bundle to the fermions of one generation. Then the anomalies no
longer cancel, and \eqref{eq:locking} is violated. If we now add a second such fermion, of hypercharge
$-\tfrac16$, the anomalies again cancel, since the sum of the two hypercharges and the sum of their
cubes both vanish. Nonetheless, \eqref{eq:locking} is still violated, and now by two fields. Moreover,
\eqref{eq:locking} applies also to the Higgs, which, being a scalar, does not contribute to the anomalies
in question.

So far, I have considered what the cancellation of anomalies implies about the matter. The remainder of this
Section will consider the converse question: given the bundles in which the matter fields take their values,
what can we infer about the geometrical structure of $C$ and $W$? I will argue that we can infer that their
determinant lines are paired; and that we can infer this either from the cancellation of the mixed
anomaly or, independently, from just one of the interactions of the quarks with the Higgs.

\subsection{The assembly of particle types}\label{sec:assembly}
Let us look again at the second column of Table~\ref{table:matter}. The
five fermion bundles are precisely the summands obtained by taking
the dual and the second exterior power of $E=C\oplus W$,
\be\label{eq:packages}
 E^* = \underbrace{C^*}_{d^c}\oplus\underbrace{W^*}_{\ell_L}, \qquad \Lambda^2E = \underbrace{(C\otimes W)}_{q_L}\oplus\underbrace{\Lambda^2C}_{u^c}\oplus\underbrace{\Lambda^2W}_{e^c},
\ee
with each summand labelled by the corresponding Standard Model field.
The hypercharges follow from \eqref{eq:Yarith}. In group language,
\be
E^*\oplus\Lambda^2E = \bar{\mathbf5}\oplus\mathbf{10}
\ee
contains exactly one fermion generation, apart from a possible
gauge-singlet right-handed neutrino \citep{BaezHuerta}.

Note that, in order to form $E^*\oplus\Lambda^2E$, it is not necessary to know how $E$ splits, or even that it
splits. So if we had learnt only later that $E$ splits into summands of dimensions three and two, we would have
found just the bundles of the five fermions of one generation, each of them occurring once.

\subsection{Have we assumed unification?}\label{sec:dynamical}

At this point, one may suspect that I have assumed unification all along, since $E^*$ and $\Lambda^2E$ are
precisely the bundles that are used in $\SU(5)$ unification. But this is not the case. Here the splitting
$E=C\oplus W$ is given from the start, and so $W^*$ is available for the left-handed lepton whether or not we make any
use of $C^*$. That is: we could have introduced the left-handed lepton without also introducing the down antiquark.

In contrast, suppose that we were given only a rank-five Hermitian bundle $E$, with a volume form. Then
\begin{equation}
  \Aut(E_x,\langle\cdot,\cdot\rangle_x,\epsilon_x)\simeq\SU(5),
\end{equation}
and we have as yet no distinguished two-plane whose dual we could
use for the leptons. Such a plane can be singled out by a field,
a traceless self-adjoint endomorphism $\Phi$ of $E$, i.e.\ by an adjoint Higgs. We give $\Phi$ a kinetic term
$\|\nabla\Phi\|^2$ and a potential with a stable minimum $\Phi_0$
having two eigenvalues of multiplicities three and two
\citep[for examples see][]{Li1974}.
We call the eigenspaces $C$ and $W$. Tracelessness gives
$3\lambda_C+2\lambda_W=0$, so, up to a choice of sign,
$\Phi_0=vT$ with $v>0$ and $T$ as in \eqref{eq:vev}.

Now, we should be able to say in which bundle the lepton takes its values even when $\Phi=0$, i.e.\ when $W$ is not
distinguished from $C$. For example, we could use $E^*$, since from $E^*$ we can project onto $W^*$ once we are given
$\Phi_0$; but in introducing $E^*$ we have also introduced $C^*$. Similarly, in $\Lambda^2E$,
$\Lambda^2W$ comes together with $C\otimes W$ and $\Lambda^2C$.
We therefore have to introduce the whole of $E^*$ and of $\Lambda^2E$, i.e.\ what are usually called complete $\SU(5)$ multiplets.

In this theory the splitting is given by the value of a field, just as the electroweak Higgs
gives the splitting of $W$ in \S\ref{sec:mixing}, and the
covariant derivative can mix the colour and weak spaces. The gauge bosons that do the mixing acquire their masses by coupling to
$\Phi$, and their interactions can mediate proton decay
\citep{DorsnerPerez2005,Takenaka2020}.

But when we fitted the fermions into $E^*$ and $\Lambda^2E$, the splitting was fixed; and so we can hardly
infer, from the fit alone, that the splitting is dynamical.

\subsection{The shared volume form and the Yukawa terms}\label{sec:colour}

In this Section, I will show how the shared volume form enters one of the observed interactions. The interactions in question are the Yukawa terms, from which the up quark, the down quark and the electron acquire their masses. For one
generation, they are usually written as
\be\label{eq:yukawas}
 q_L\,u^c\,h,\qquad q_L\,d^c\,h^\dagger,\qquad \ell_L\,e^c\,h^\dagger,
\ee
respectively, where I have omitted the coupling constants, the complex conjugate terms and the spinor indices (which are
contracted in the same way in all three cases). Each term couples a left-handed quark or lepton to the charge conjugate of a
right-handed one and to the Higgs, where the Higgs appears as $h$ in the first term, and as $h^\dagger$ in the other two.

But this notation does not say what is meant by the product of the three fields. At each $x$, their values belong to three
different vector spaces, while their product should be a complex number. So, for each term, we need a map from the tensor product
of these three spaces to $\C$, i.e.\ a Yukawa map.

In the symmetry-first approach, the Yukawa map is required to be invariant under the group. In each of the three cases, this
requirement determines the map up to a complex factor, which can be absorbed into the coupling constant \citep{Gomes_particles}.
In the geometry-first approach, by contrast, we would like to construct the map from the geometrical structures with which the
fibres have already been endowed. There are two such structures, viz.\ the inner product and the volume form, and each of them gives us a
way of obtaining a number.

The first way is to evaluate a covector on a vector. This does not
require any further structure if we already have a covector; and if we do not, we can use the inner product to turn a
vector into one. In fact, this has already been done in \eqref{eq:yukawas}, where
\be\label{eq:hdagger}
 h^\dagger(x)=\langle h(x),\cdot\rangle\in W_x^*.
\ee
The second way is to take the wedge product of five vectors in $E_x$. This product belongs to the one-dimensional space
$\Lambda^5E_x$, in which we have distinguished a non-zero vector, $\epsilon(x)$, and so it can be written as
$\lambda\epsilon(x)$, for a unique $\lambda\in\C$.\footnote{Up to a convention about complex conjugation, $\lambda$ is also the value of the Hodge star on $\lambda\epsilon$. In
general, the Hodge star depends on both the inner product and the volume form; but for forms of the highest degree, as
here, the volume form suffices.} As we will now see, the up quark requires this second procedure, while the first one suffices for the down quark and the
electron.

By \eqref{eq:packages}, the bundles of $q_L$, $u^c$ and $h$
are $C\otimes W$, $\Lambda^2C$ and $W$, respectively. So there is
not a single covector index to contract. But we do have, between
the three of them, precisely the three colour and two weak indices
we need to form a volume element of $E$. If
$q_L=c\otimes w$ and $u^c=\xi$ at $x$, we take the wedge product of the colour
factors and that of the weak factors, and obtain
\be\label{eq:upterm}
 (c\wedge\xi)\otimes(w\wedge h)\ \in\
 \Lambda^3C\otimes\Lambda^2W\cong\Lambda^5E .
\ee
(The result for a sum of such products follows by linearity.) Now, since we did not choose a unit of volume for $C$, or one for $W$, we cannot express $c\wedge\xi$ and $w\wedge h$ as
numbers separately. But we did choose a unit of volume for $C\oplus W$, and so the product in \eqref{eq:upterm} can be
written as $\lambda\epsilon$; it is this $\lambda$ that enters the interaction. Thus the up-quark term is the restriction
of the map
\be\label{eq:upvolume}
 \Lambda^2E\otimes\Lambda^2E\otimes E
 \longrightarrow\Lambda^5E\longrightarrow\C,
\ee
in which we first take the wedge product and then send $\lambda\epsilon$ to $\lambda$.
Note that $w\wedge h$ vanishes when $w$ is proportional to $h$, and so only the component of $q_L$ along $N^\perp$
(\S\ref{sec:mixing}) contributes to this term: this component is the left-handed up quark.

Thus $h$ gives rise to two linear maps on $W$. The first is $h^\dagger$, which takes $w$ to $\langle h,w\rangle$, and
which requires only the inner product. The second takes $w$ to the area element $w\wedge h$, and we could call it the
\emph{symplectic dual} of $h$. If $W$ had a volume form of its own, this second map would also be a covector. But since $W$
shares its volume form with $C$, the map takes its values in $\Lambda^2W$, and we obtain a number only once we include the
colour factor.

In the product theory of \S\ref{sec:primer} we would also need a volume form, but only that of the weak bundle. For in that
theory the three fields take their values, respectively, in
\[
 C_0\otimes W_0\otimes L_1,\qquad
 C_0^*\otimes L_1^{-4},\qquad W_0\otimes L_1^3 .
\]
Here the exponents of $L_1$ add up to zero, and the colour covector of the up antiquark can be evaluated on the colour
vector of the left-handed quark. So we can deal with colour without appealing to the volume form on $C_0$, and we are left with
two weak vectors, whose wedge product can be expressed as a multiple of the volume form on $W_0$. In \eqref{eq:upterm}, by
contrast, the up antiquark is a colour bivector instead of a covector; and so we can extract a number from the colour volume
element only in conjunction with the weak volume element.

For the down quark, we already have a colour covector, $d^c$. That is because $d^c$ is the charge conjugate of the
right-handed down quark, which has three colours and hypercharge $-\tfrac13$, just like a vector in $C$
(\S\ref{sec:weight}). So the right-handed down quark takes its values in $C$, and $d^c$ takes its values in $C^*$, as in
\eqref{eq:packages}. (The right-handed up quark also has three colours, but its hypercharge is $\tfrac23$, which is why
$u^c$ takes its values in $\Lambda^2C$ instead.) And, since we used the inner product to obtain $h^\dagger$, we
also have a weak covector. If we evaluate each of these two covectors on the corresponding factor of $q_L=c\otimes w$, we obtain
\be\label{eq:downterm}
 d^c(c)\,\langle h,w\rangle .
\ee
As we saw, $w\wedge h$ vanishes when $w$ is along $h$; but $\langle h,w\rangle$ vanishes when $w$ is orthogonal to $h$. So this time it is the component
of $q_L$ along the Higgs, i.e.\ the left-handed down
quark, that contributes.

In the remaining term both covectors, $\ell_L$ and $h^\dagger$, are
weak covectors. We can therefore evaluate the pair on the weak
bivector $e^c$. Writing
$e^c=w_1\wedge w_2$, we get
\be\label{eq:electronterm}
 \ell_L(w_1)\,\langle h,w_2\rangle-\ell_L(w_2)\,\langle h,w_1\rangle ,
\ee
where the minus sign is due to the antisymmetry of $w_1\wedge w_2$.
Wherever $h$ is non-zero we can choose $w_2=h/\|h\|$ and take
$w_1$ orthogonal to $h$. The second contribution then vanishes, and the first is
$\|h\|\,\ell_L(w_1)$. So here only the projection of $\ell_L$ onto $(N^\perp)^*$ contributes, i.e.\
what we called the left-handed electron in \S\ref{sec:mixing}.

Both terms are restrictions of the contraction
\be\label{eq:downvolume}
 E^*\otimes\Lambda^2E\otimes E^*\longrightarrow\C,
\ee
which does not involve the volume form.
In a unified theory \eqref{eq:downvolume} comes with a single
coefficient, which relates the masses of the down quark and the electron.
But as long as the splitting is fixed, we can use
its projectors to give the two terms different coefficients, and so the two
masses remain independent.

To sum up: we were able to construct all three Yukawa terms from the inner product and the volume form, without having to
look for the invariants of a group. For the down quark and the electron, the inner product suffices. For the up quark, by
contrast, we need a volume form, and the one that $C$ and $W$ share is all we need. This is our first reason for introducing it.

\subsection{The same structure and anomaly cancellation}\label{sec:anomalies}

I now turn to the second reason for introducing the shared volume form. First, I will briefly recall what an anomaly is.
Suppose that we integrate over the fermionic fields, for a fixed connection; and that we then do the same for a gauge-equivalent
connection. At first sight, the two results must agree. For we can apply the corresponding gauge transformation to the fermionic
fields, and thereby recover the original action; and since we are integrating over \emph{all} the fermionic fields, this seems to be
no more than a change of the variables of integration. But this argument assumes that the \emph{measure} of integration is also
invariant, and for chiral fermions this need not be the case. If it is not, the symmetry of the classical theory fails to be a
symmetry of the quantum theory, and we say that there is an \emph{anomaly}.

For a global symmetry, the consequence may just be that a conservation law fails. But here the two connections
represent one and the same physical situation, to which the theory would be assigning different amplitudes; and so the theory
would be inconsistent \citep{Bilal2008}.

Nonetheless, the change of variables involves \emph{all} the fermionic fields, and so the anomalous phases that are due to different
fields may cancel each other. Whether they do depends on the bundles in which the fields take their values, and on the
connections on these bundles. There are several contributions to be considered. Some of them involve only the gauge fields; but the one
that I will focus on also involves the curvature of spacetime, and is therefore called the \emph{mixed gauge--gravitational anomaly}
\citep{AlvarezGaumeWitten1984}.

For the latter to vanish we must get zero upon adding the hypercharges
of all the left-handed fermions. And indeed, counting separately the
three colours and the two weak components, we get
\[
  6(\tfrac16)+3(-\tfrac23)+3(\tfrac13)+2(-\tfrac12)+1=0.
\]
But this way of doing the calculation is somewhat roundabout: we first use the splitting of $E$ into $C$ and $W$ to distinguish the
various fields, and then add up the contributions of all of them; whereas, as I remarked in \S\ref{sec:assembly}, the
fermion bundle $E^*\oplus\Lambda^2 E$ can be specified without any knowledge of the splitting.

So here is another way of doing the same sum. Take an orthonormal basis $e_1,\ldots,e_5$ of $E_x$ adapted to the splitting, and let
$y_i$ be the hypercharge of $e_i$. Then $y_1$, for example, is counted once with a minus sign, for the covector dual to $e_1$; and it is
counted four times with a plus sign, namely, once for each $e_1\wedge e_j$, with $j\neq 1$. So, in total, $y_1$ is counted three times.
And since the same is true of the other basis vectors, the sum is
\be\label{eq:threetimes}
 3(y_1+y_2+y_3+y_4+y_5),
\ee
that is, three times the hypercharge of the volume element $e_1\wedge\cdots\wedge e_5$. And this is zero, since the volume element is
preserved.

The same count also shows how the mixed anomaly is related to the up-quark term. Suppose the volume element were not required to be preserved, so that the abelian factor could act on $C$ with one charge, $p$, and on $W$
with another, $q$ (cf.\ \S\ref{sec:quantisation}). The product \eqref{eq:upterm} of the
three fields in the up-quark term has three colour indices and two weak indices, and so its charge is $3p+2q$; whereas, by
\eqref{eq:threetimes}, the charges of the fermions add up to $3(3p+2q)$. So the up-quark term is invariant exactly when the
mixed anomaly cancels, namely, when $3p+2q=0$; and this is just the condition for the volume form to be preserved. I will prove
a more general version of this result in \S\ref{sec:converse}.

The other local anomalies cancel for the same reason. Let $\mathcal F(E)=E^*\oplus\Lambda^2E$, with the connections induced
from $E$. We can
collect all the \emph{local} anomalies, i.e.\ those that appear already under gauge transformations close to the
identity, into a single six-form,\footnote{The six-form lives on a space of two dimensions
more than spacetime. The descent equations give us the anomaly in
four dimensions \citep{Bilal2008}.} the \emph{anomaly polynomial}, which we
construct from the curvatures of the matter bundle and of spacetime, and the local anomalies cancel if this
form vanishes. For left-handed fermions on ordinary spin backgrounds in
four spacetime dimensions, it is
\be\label{eq:anomalyfactor}
 I_6\bigl(\mathcal F(E)\bigr)
 =\operatorname{ch}_3\bigl(\mathcal F(E)\bigr)
 -\frac{p_1}{24}\operatorname{ch}_1\bigl(\mathcal F(E)\bigr)
 =c_1(E)\left(\operatorname{ch}_2(E)-\frac{p_1}{8}\right).
\ee
The term multiplying $p_1$, the first Pontryagin form of the tangent
bundle, gives the mixed anomaly. The other term gives the local gauge
anomalies. In rank five both terms have a common factor, $c_1(E)$.\footnote{I write $\operatorname{ch}_k$ for the component
of degree $2k$ of the Chern character. It is proportional to the trace
of the $k$th power of the curvature. For the last equality in
\eqref{eq:anomalyfactor}, see \citet{GomesMuntzAnomalies}.}

Now recall \eqref{eq:detconnection}. Since the connection preserves
$\epsilon$, the global trace vanishes (equivalently, the traces of the two blocks cancel). Hence the determinant
curvature vanishes as well, $c_1(E)=\tfrac{i}{2\pi}\Tr F_E=0$ as a differential
form, and with it the whole of \eqref{eq:anomalyfactor}. Decomposing
the matter as in \eqref{eq:packages} gives back the separate anomaly
equations.

Thus the volume form that we needed for the up-quark term also ensures that the local anomalies cancel. And we do not have
to add up the contributions of the various fields separately for each anomaly, since there is a single reason for all of
these cancellations: the connection preserves the volume form of $E$.

\subsection{From the matter to the pairing}\label{sec:converse}

We used the pairing of the determinant lines for both the up-quark term and the cancellation of the anomalies. But is it strictly needed for either?

To answer this question, we should first see how much freedom is gained by unfreezing the volume form. So let us retain the two Hermitian
bundles $C$ and $W$, the five fermion bundles of \eqref{eq:packages} and the Higgs in $W$, but leave the phases of the volume elements of $C$
and $W$ completely free. Then, besides the eight generators of $\SU(3)$ and the three of $\SU(2)$, there are \emph{two} independent
generators, one for the changes of phase in each space. In total, this gives thirteen generators, i.e.\ those of $\U(3)\times\U(2)$, which is
one too many for the Standard Model.\footnote{For a theory in
which one keeps all thirteen, see \citet{HerreroBrocal2025}. They
gauge $\U(3)\times\U(2)$, identify the additional generator with
$B-L$ and obtain the hypercharge assignments by requiring consistency
of the resulting theory.}

But the fact that there is one generator too many does not yet tell us which condition to impose. For example, we could fix a volume form on
$C$ and leave $W$ alone, or vice versa; that is, we could require either $\det g_C=1$ or $\det g_W=1$. So we need a further reason for
requiring, as in \eqref{eq:detcond}, that $\det g_C\det g_W=1$.

Since the question can be answered fibre by fibre, let $C$ and $W$
now stand for a single colour and weak space, respectively. Let $K$
be any closed, connected, twelve-dimensional subgroup of
$\U(3)\times\U(2)$ containing $\SU(3)\times\SU(2)$. Thus all the
groups under consideration have the Standard Model Lie algebra.

\begin{proposition}\label{prop:converse}
Suppose that $E=C\oplus W$, that the fermions take values in
$\mathcal F(E)=E^*\oplus\Lambda^2 E$ and the Higgs in $W$.
Then the following three conditions on $K$ are equivalent.
\begin{enumerate}
\item[(i)] There is a non-zero $K$-invariant contraction
$(C\otimes W)\otimes\Lambda^2 C\otimes W\to\C$ of the kind required
for the up-type Yukawa term.
\item[(ii)] The fermions have no mixed gauge--gravitational anomaly.
\item[(iii)] $K=S(\U(3)\times\U(2))$.
\end{enumerate}
If these conditions hold, the contraction in (i) is unique up to
scale and the local gauge anomalies all cancel.
\end{proposition}

\begin{proof}
Consider first (i). Even invariance under the subgroup
$\SU(3)\times\SU(2)$ of $K$ leaves us very little freedom.
For $\Lambda^2C$ is dual to $C$ as
an $\SU(3)$ representation, and $W$ is self-dual as an $\SU(2)$
representation. So, by Schur's lemma, in each case the invariant
pairing is unique up to scale. The two wedge products in
\eqref{eq:upterm} supply just these pairings, with values in
$\Lambda^3C$ and $\Lambda^2W$, respectively.

All that remains is to apply a non-zero linear functional to
$\Lambda^3C\otimes\Lambda^2W$. But on this one-dimensional space
$(g_C,g_W)$ acts by multiplication by $\det g_C\det g_W$. Hence
\emph{any} such functional will do if $\det g_C\det g_W=1$
throughout $K$, and otherwise \emph{none} will. Thus (i) is
equivalent to $K\subseteq S(\U(3)\times\U(2))$. The two groups
have the same dimension and the latter is connected, being the
image of the connected group in \eqref{eq:themap}. So the inclusion
is an equality. This proves the equivalence of (i) and (iii), as
well as uniqueness up to scale.

As to (ii), choose any generator of $K$ and diagonalise it on $E$.
If we now read $y_i$ as the eigenvalue of this generator on $e_i$,
the counting which led to \eqref{eq:threetimes} goes through
\emph{verbatim}. Thus what we require to vanish, i.e.\ the trace
of the generator on the fermions, is three times its trace on $E$.
Equivalently, at the level of the determinant lines,
\be\label{eq:detmatter}
 \det\bigl(E^*\oplus\Lambda^2E\bigr)\cong(\det E)^{3}.
\ee
So (ii) requires every generator to be traceless on $E$. Since $K$ is connected, this is just
the condition that $K$ act trivially on $\det E$, as in (i).
The remaining assertion follows from \eqref{eq:anomalyfactor}.
\end{proof}

\noindent Here I took the matter bundles of
\S\ref{sec:assembly} as given. Appendix~\ref{sec:assignments} considers another
choice of bundles with the same quantum numbers, and gives a reason for preferring the one that I have made.

In sum, the answer to our question is yes: given the matter bundles of \S\ref{sec:assembly}, the up-quark term and the
cancellation of the mixed anomaly each require $C$ and $W$ to share a volume form. So, once we know the Lie algebra of the
Standard Model, it is enough to know that the up quark couples to the Higgs as in \eqref{eq:upterm}, or that the mixed anomaly
cancels, in order to infer that the group acting on $C\oplus W$ is $S(\U(3)\times\U(2))$.

\section{Fundamental and constructed bundles}\label{sec:primitive}

All the known matter fields can be constructed from just two bundles, $C$ and $W$, that share a volume form. In this Section, I will argue that this
gives us a good reason for taking these two bundles to be \emph{fundamental}. And if they are, then the gauge group is $\GSM^{\Z_6}$, since in
geometry-first the gauge group is the group of automorphisms of the fundamental bundles. I will then show that this is a physical hypothesis, and not just a
choice of description, since it would be confirmed by the observation of a single magnetic charge.\footnote{Here the alternatives are the bundles of the other three theories. One might also ask whether $E$ is itself more
fundamental than $C$ and $W$, since the fermions of each generation fill $E^*\oplus\Lambda^2E$. But the Higgs takes its values in $W$ alone, and to
obtain $C$ and $W$ from $E$ we would have to introduce a further field (\S\ref{sec:dynamical}). So the known matter fields do not give us the same
reason for this further step. The magnetic charge described below would not exclude it; but the group that preserves the splitting would still be
$\GSM^{\Z_6}$.}

A possibility we haven't yet considered is that  $C$ and $W$ are themselves constructed from other bundles. Let us start, for instance, with the bundles $C_0$, $W_0$ and $L_1$ of
\S\ref{sec:primer}, whose automorphisms form the product group. From them we can construct
\be\label{eq:constructed}
 C=C_0\otimes L_1^{-2},\qquad W=W_0\otimes L_1^{3}.
\ee
The volume forms on $C_0$ and $W_0$ give us $\Lambda^3C\cong L_1^{-6}$ and
$\Lambda^2W\cong L_1^{6}$. These two lines are dual to each other, and so
$C\oplus W$ has a fixed volume form. Moreover, for the left-handed quark and lepton we recover the
bundles of \S\ref{sec:primer},
\[
 C\otimes W\cong C_0\otimes W_0\otimes L_1,\qquad
 W^*\cong W_0^*\otimes L_1^{-3}\cong W_0\otimes L_1^{-3},
\]
where in the last step we used the volume form on $W_0$. We can therefore build
all the known matter fields from the constructed $C$ and $W$, and the Yukawa and anomaly arguments go
through unchanged.\footnote{This is why Proposition~\ref{prop:converse} does not by itself fix the global form. The product group acts on the constructed bundles through the map
$p$ of \eqref{eq:themap}, whose kernel, $\langle\zeta\rangle$, acts trivially on $C$ and $W$, but not on $L_1$. So the proposition fixes the \emph{image} of the gauge
group action on $C$ and $W$; and this image is the gauge group itself only if $C$ and $W$ are fundamental.} The same holds in the $\Z_2$ and $\Z_3$
rows.\footnote{We write $C'$ and $W'$ for the fundamental bundles of either row, and
construct $C=C'\otimes K^{-1}$ and $W=W'\otimes K$. In the $\Z_2$ row
$K=\Lambda^2W'$ and $\Lambda^2W\cong K^3$. In the $\Z_3$ row
$K=\Lambda^3C'$ and $\Lambda^2W\cong K^2$.} This is why the anomalies cancel in all four theories, as
\citet[\S3.4]{GarciaMontero2019} observed
\citep[see also][]{DavighiGripaiosLohitsiri2020,GomesMuntzAnomalies}.

But if we start with $C_0$, $W_0$ and $L_1$, a matter field could also take its values in $L_1$,  and such a field would violate the projection
condition. (The same goes for the hypercharge lines of the $\Z_2$ and $\Z_3$ rows.) But all of the known matter fields behave as if $C$ and $W$ suffice, i.e.\ as if there were no
independent $L_1$. So, if we postulate $C_0$, $W_0$ and $L_1$, we can guarantee this only by stipulating that all matter is to be constructed from the $C$ and $W$ of \eqref{eq:constructed};
and we would still have to explain why, having gone to the trouble of introducing $L_1$, we should forbid a matter field to take its values in it. If $C$ and $W$ are themselves the only fundamental bundles, there
is no corresponding restriction to be explained. Thus the known matter fields give us a good reason for taking $C$ and $W$ to be fundamental, and no reason for
postulating $C_0$, $W_0$ and $L_1$.

Nonetheless, one might ignore this kind of abductive inference and regard the difference between the two theories as merely verbal, since, once all matter is stipulated to be constructed from $C$ and $W$, they admit the same matter fields. Surprisingly, there is still a
physical difference between taking $C$ and $W$ as fundamental and constructing them.

\begin{figure}[htbp]
\centering
\begin{tikzpicture}[>=stealth,font=\small]
\begin{scope}[shift={(0,0)}]
  \fill[black!4] (0,0) circle (1.5);
  \fill[black!14] (-1.5,0) arc (180:360:1.5) arc (0:-180:1.5 and 0.42);
  \draw (0,0) circle (1.5);
  \draw[thick] (-1.5,0) arc (180:360:1.5 and 0.42);
  \draw[thick,dashed] (-1.5,0) arc (180:0:1.5 and 0.42);
  \foreach \a in {25,65,...,345} {\draw[->] (\a:1.58) -- (\a:2.1);}
  \fill (0,0) circle (2pt) node[right] {charge};
  \draw[->,thick] (-0.12,-0.419) -- (0.1,-0.419) node[below] {$\varphi$};
  \node at (0,0.95) {north};
  \node at (0,-1.1) {south};
  \node at (0,-2.75) {(a)};
\end{scope}
\newcommand{\dial}[3]{%
  \begin{scope}[shift={(#1,#2)}]
  \draw[black!45] (0,0) circle (0.46);
  \draw[densely dashed,thick] (0,0) -- (90:0.46);
  \draw[->,line width=1.2pt] (0,0) -- (#3:0.46);
  \end{scope}}
\foreach \j/\lab in {0/0,1/\frac{\pi}{3},2/\frac{2\pi}{3},3/\pi,4/\frac{4\pi}{3},5/\frac{5\pi}{3},6/2\pi} {
  \pgfmathsetmacro{\x}{4.3+1.25*\j}
  \pgfmathsetmacro{\p}{90+60*\j}
  \pgfmathsetmacro{\q}{90+10*\j}
  \dial{\x}{1.15}{\p}
  \dial{\x}{-1.35}{\q}
  \node at (\x,-0.1) {$\lab$};
}
\node at (3.45,-0.1) {$\varphi=$};
\node at (3.35,1.15) {(b)};
\node at (3.35,-1.35) {(c)};
\end{tikzpicture}
\caption{The degree of a line bundle over a sphere that surrounds a magnetic charge. (a)~The sphere is divided into two hemispheres, which meet at
the equator; the arrows outside it represent the magnetic field. (b)~A line bundle of degree one. Each circle represents the unit vectors in the fibre over a point of the equator: the
dashed line is the unit vector chosen on the northern hemisphere, and the arrow is the unit vector chosen on the southern hemisphere. The phase between them is the transition function $\tau(\varphi)$, which
winds once round the circle as we go once round the equator. (c)~What would happen if the degree were $\tfrac16$. The points $\varphi=0$ and $\varphi=2\pi$ are the
same point of the equator, but the phase has not returned to its initial value; and so there is no such line bundle.}
\label{fig:sphere}
\end{figure}
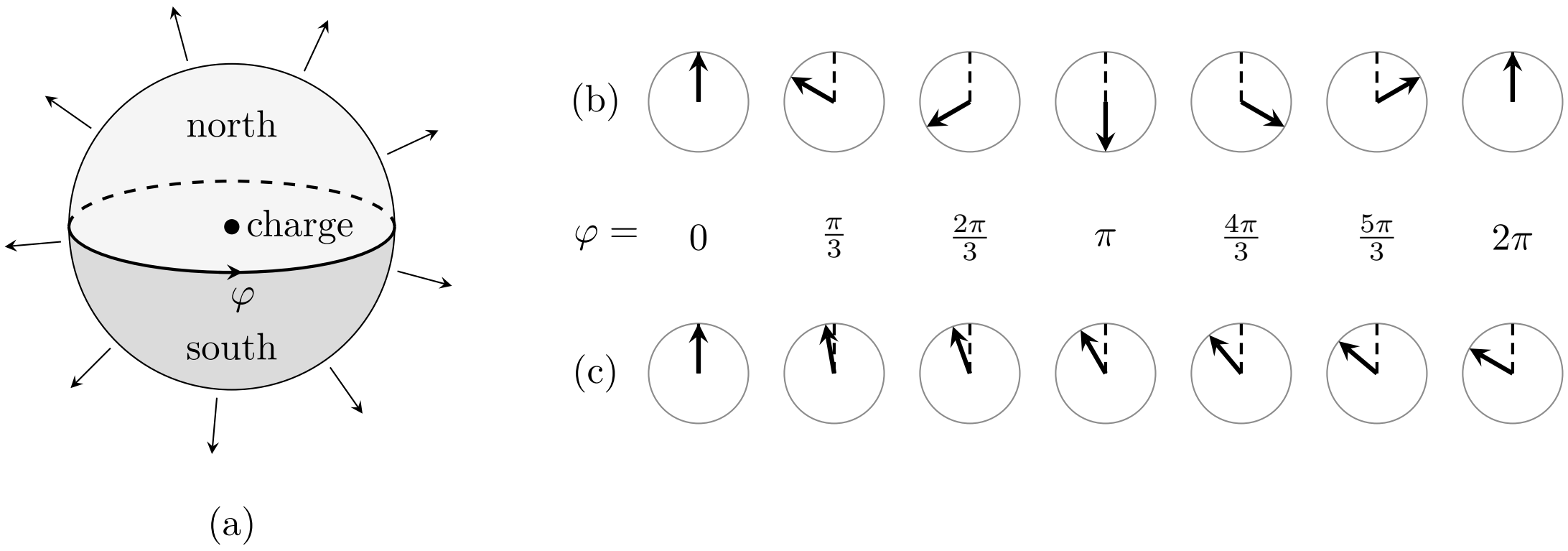

The difference lies in the magnetic charges that are possible, and so I will first recall how to describe a magnetic charge in terms
of bundles. The field is not defined at the position of the charge itself; and so we surround the charge with a small sphere, and
consider the bundles over this sphere (Figure~\ref{fig:sphere}(a)). Consider a particle that takes its values in a line bundle, such as the right-handed
electron. The curvature of this line bundle is the magnetic field, as felt by that particle.

Now, over each of the two hemispheres, we can choose a unit vector in each fibre of the line bundle, in a continuous manner. On the
equator, where the hemispheres meet, the two choices of unit vectors must differ by a phase, viz.\ the transition function
(see \citet[Part~II]{BaezMuniain1994} for transition functions and curvature on vector bundles). And if we go once round
the equator, this phase must return to its initial value, so it winds round the circle a whole number of times (Figure~\ref{fig:sphere}(b)). This number is the
\emph{degree} of the line bundle; and it is also equal to the magnetic flux through the sphere, divided by $2\pi$.\footnote{To see this, let $s_N$ and $s_S$ be the unit vectors chosen over the northern and southern hemispheres, with $s_S=\tau s_N$ on the equator, and write
$\nabla s_N=A_N s_N$ and $\nabla s_S=A_S s_S$. Then $F_{\mathcal L}=\d A_N$ and $F_{\mathcal L}=\d A_S$ over the respective hemispheres, while on the
equator $A_S=A_N+\tau^{-1}\d\tau$. The equator is the boundary of both hemispheres, but with opposite orientations; and we take $\varphi$ to increase in
the direction in which it bounds the northern hemisphere, as in Figure~\ref{fig:sphere}(a). So, by Stokes' theorem,
\[
 \int_{S^2}F_{\mathcal L}=\oint A_N-\oint A_S=-\oint\tau^{-1}\d\tau=-2\pi i\,k,
\]
where $\tau=e^{ik\varphi}$, as in \eqref{eq:degree}. Multiplying by $i/2\pi$, we obtain $k$.} That is, if $\varphi$ is
the angle round the equator, suitably oriented, we can choose the unit vectors so that the transition function of a line bundle $\mathcal L$ is
\be\label{eq:degree}
 \tau(\varphi)=e^{ik\varphi},\qquad\text{with}\quad k=\deg\mathcal L=\frac{i}{2\pi}\int_{S^2}F_{\mathcal L}\ \in\ \Z,
\ee
where $F_{\mathcal L}$ is the curvature of $\mathcal L$ \citep{WuYang1975}. (The factor of $i$ is there because $F_{\mathcal L}$ is imaginary.) Since
the transition functions of a tensor product multiply, we have
\be\label{eq:degreesadd}
 \deg(\mathcal L\otimes\mathcal L')=\deg\mathcal L+\deg\mathcal L',\qquad
 \deg\mathcal L^*=-\deg\mathcal L .
\ee

We can now compare the two cases. Suppose, first, that $C$ and $W$ are constructed as in \eqref{eq:constructed}. Then
$\Lambda^2W\cong L_1^6$; and since the degree of $L_1$ is an integer, the degree of $\Lambda^2W$ is a multiple of six, on
\emph{any} sphere. Suppose, instead, that $C$ and $W$ are fundamental. Then the shared volume form requires only that the degrees of
$\Lambda^3C$ and $\Lambda^2W$ be opposite, and so the degree of $\Lambda^2W$ can be any integer. If we include the two intermediate
cases, in which $C$ and $W$ are constructed from the fundamental bundles $C'$ and $W'$ of the $\Z_2$ or of the $\Z_3$ row, we have:
\be\label{eq:fourdegrees}
 \deg\Lambda^2W\in
 \begin{cases}
 6\,\Z & \text{for }\Gamma=1,\text{ where }\Lambda^2W\cong L_1^6;\\
 3\,\Z & \text{for }\Gamma=\Z_2,\text{ where }\Lambda^2W\cong(\Lambda^2W')^3;\\
 2\,\Z & \text{for }\Gamma=\Z_3,\text{ where }\Lambda^2W\cong(\Lambda^3C')^2;\\
 \Z & \text{for }\Gamma=\Z_6,\text{ where $C$ and $W$ are fundamental.}
 \end{cases}
\ee

The simplest example of the difference is a magnetic charge for which $\Lambda^2W$ has degree one. Let $J$ be a line bundle of degree
one, and let $\mathbf1=S^2\times\C$ be the trivial line bundle, whose degree is zero. Since $W$ has rank two and $C$ has rank three, we can take them to be
sums of two and of three line bundles, respectively:
\[
 W=J\oplus\mathbf1,\qquad
 C=J^*\oplus\mathbf1\oplus\mathbf1 .
\]
On the equator, their transition functions are the diagonal matrices
\[
 \tau_W=\mathrm{diag}(e^{i\varphi},1),\qquad
 \tau_C=\mathrm{diag}(e^{-i\varphi},1,1).
\]
The transition functions of $\Lambda^2W$ and $\Lambda^3C$ are the determinants of these matrices, i.e.\ $e^{i\varphi}$ and $e^{-i\varphi}$. So
$\Lambda^2W$ has degree one and $\Lambda^3C$ has degree minus one; and since the product of the two determinants is one, $C\oplus W$ has a volume form. But a degree of one
is allowed only in the last case of \eqref{eq:fourdegrees}. In the first case, for instance, $L_1$ would need to have degree $\tfrac16$; and so, as we go once
round the equator, its transition function would go only a sixth of the way round the circle, and would not return to its initial value (Figure~\ref{fig:sphere}(c)).\footnote{More generally, a pair $C$, $W$ with a shared volume form can be constructed as in
\eqref{eq:constructed} just in case the integral Chern class $c_1(W)$ is
divisible by six.} So, of the four theories, only the
quotient by $\Z_6$ admits this magnetic charge
\citep[cf.][]{Tong_lines,Alonso2025}.

Now recall that $\Lambda^3C$ is the line bundle of the right-handed electron, and that its degree is the opposite of that of $\Lambda^2W$. Thus, if we found a  magnetic
charge for which the line bundle of the right-handed electron had degree one or minus one, we could infer that $C$ and $W$ were fundamental and had not been constructed from
the bundles of any of the other three theories.

In sum, that $C$ and $W$ are fundamental is the simplest hypothesis that accounts for the known matter fields. Moreover, it is a physical hypothesis. For it would be refuted by a single matter field
that violated the projection condition, and it would be confirmed by a single magnetic charge of the kind just described, in which case the gauge group of the Standard Model would be $\GSM^{\Z_6}$.

\section{Conclusion}\label{sec:reach}

In \S\ref{sec:intro}, I raised the worry that geometry-first explanations come too cheaply. I believe that this worry might be justified for an explanation whose only merit was that it recovered a given group. For, as we have seen, any of the four groups that give rise to the Lie algebra of the Standard Model could
have been recovered in this way. 

However, given the matter bundles of \S\ref{sec:assembly}, there were two other reasons for
endowing $C\oplus W$ with a volume form: the coupling of the up quark to the Higgs
(\S\ref{sec:colour}), and the cancellation of the mixed gauge--gravitational anomaly (\S\ref{sec:anomalies}). These are each sufficient, and indeed
quite different physical requirements (although, by Proposition~\ref{prop:converse}, given these matter bundles, each requirement is satisfied just when the other is).

To see what such a reason amounts to, consider again the up and down antiquarks, which take their values in $\Lambda^2C$ and
$C^*$, respectively. If we had a volume form on $C$, we could use it to turn a bivector into a covector. But we have only a volume
form on $C\oplus W$. Thus,  in turning the bivector into a covector, we are left with an extra factor, $(\Lambda^2W)^*$. And it is this factor that 
accounts for the difference of one unit of hypercharge between the two antiquarks. Thus the same volume form that we needed in order to
couple the up quark (but not the down quark) to the Higgs also explains this difference relative to the down quark.

Of course, we could equally well have inferred that the hypercharges of the two antiquarks differ by \emph{an integer} in the
principal-bundle formalism, by taking the quotient by $\Z_6$ as the structure group. And it is likely that what I have said about the individual particles can also be restated in symmetry-first terms in a more roundabout, seemingly arbitrary way. For
instance, instead of saying that the right-handed electron takes its values in $\Lambda^3C$, we could say that it transforms in the representation $\det g_C$, and infer the same
quantum numbers.\footnote{In this representation, $(g_C,g_W)$ acts as multiplication by the number $\det g_C$. This number is one if $g_C$ is in $\SU(3)$ and $g_W$ is in
$\SU(2)$, and so the right-handed electron is a colour and weak singlet. And for a hypercharge transformation, $g_C=e^{-i\theta/3}\mathbf1_3$ and
$g_W=e^{i\theta/2}\mathbf1_2$, this number is $e^{-i\theta}$, and so its hypercharge is $-1$.} But if we start from the group, this is just one of its many representations;
whereas if we start from the bundles, a volume element is one of the first things that we can construct from $C$. Similarly for the left-handed electron: once we
ask in which space it takes its values, we are led to distinguish between 
two operations, namely, parallel transport and the projection onto a line determined by the Higgs; and these two operations
need not commute.

Note that I did not have to mention the gauge group in order to say in which spaces these two particles take their values. The
same is true of the Yukawa terms, which I constructed from the inner product and the volume form (\S\ref{sec:colour}); and of the possible
magnetic charges, which depend only on the degrees of certain line bundles, once we are given the fundamental bundles
(\S\ref{sec:primitive}). I recovered the group in order to compare geometry-first with the symmetry-first approach, but these explanations
do not depend on it.

Finally, we should distinguish between a reason for endowing $C\oplus W$ with a volume form and a reason for taking $C$ and
$W$ to be fundamental. I have just mentioned two reasons of the first kind. But they are not reasons of the second kind, since two bundles that
share a volume form can be constructed in any of the four theories. Nonetheless, we do have a reason of the second kind: all the known matter fields behave as if
$C$ and $W$ suffice. And a single magnetic charge, for which the line bundle of the right-handed electron had degree one, would confirm that they are
fundamental. In this sense, we could learn more about the global form from one magnetic charge than from the hypercharges of all the known particles.

\section*{Acknowledgment}
I would like to thank Jim Weatherall for suggesting that the geometric approach might be most interesting in describing unified theories. The author gratefully acknowledges funding from the European Research Council, Grant 101088528 COGY.

In revising this paper I used generative AI to adapt passages from a
longer draft, to draft some of the new text, and to prepare the
\LaTeX{} files. The  idea of using magnetic charges in Section 6 was suggested by Claude Opus 5.6. 
\appendix
\section{What the fractional hypercharges mean}\label{sec:quantity}

In \S\ref{sec:density}, I described hypercharge in terms of the phase, $\lambda$, that is acquired by the weak volume element. One might infer
that a left-handed quark then acquires the phase $\lambda^{1/6}$. But this does not say which of the six roots to take. And a special unitary
transformation of the weak space, which does not affect the volume element at all, will in general do more to the quark than multiply it by a phase.

But in \S\ref{sec:density} I considered only a very particular change of frame, given by \eqref{eq:themap} with $g_3$ and $g_2$ both the
identity. For a simple tensor $c\otimes w$, it gives
\be\label{eq:rootphases}
 c\mapsto e^{-2i\alpha}c,\qquad w\mapsto e^{3i\alpha}w,\qquad
 c\otimes w\mapsto e^{i\alpha}\,c\otimes w,\qquad\text{while}\quad \lambda=e^{6i\alpha}.
\ee
Thus $\lambda=1$ for each of the values $\alpha=k\pi/3$, with $k=0,\ldots,5$; and for these values
\be\label{eq:sixroots}
 (\epsilon_C,\epsilon_W)\mapsto(\epsilon_C,\epsilon_W),\qquad\text{but}\qquad
 c\otimes w\mapsto e^{i\pi k/3}\,c\otimes w .
\ee
So the volume elements do not distinguish between the six roots. But for $k=1$, for example, we can undo the changes in $c$ and $w$ by a special unitary
transformation of each space, namely $(e^{2\pi i/3}\mathbf1_3,-\mathbf1_2)$:
\be\label{eq:undoroots}
 e^{2\pi i/3}\bigl(e^{-2\pi i/3}c\bigr)=c,\qquad -(-w)=w .
\ee
The two transformations together are just $\zeta$ of \eqref{eq:Z6gen}. And for a field with
$t$, $d$ and $Y$ as in \eqref{eq:locking}, they compensate each other just when
\be\label{eq:rootcompensation}
 \underbrace{e^{2\pi it/3}\,(-1)^d}_{\text{change of colour and weak frames}}\;
 \underbrace{e^{2\pi iY}}_{\text{change of root}}=1 .
\ee
This is the projection condition.

\section{How much depends on the matter bundles?}\label{sec:assignments}

In \S\ref{sec:converse} I asked what would happen if we did away
with the volume form, keeping the matter bundles fixed. But the observed quantum
numbers do not by themselves tell us which bundles to keep fixed. For let
\be\label{eq:altuc}
 D:=\Lambda^3C\otimes\Lambda^2W,\qquad
 \Lambda^2C\otimes D^{-1}\cong C^*\otimes(\Lambda^2W)^{-1}.
\ee
The shared volume form trivialises $D$, and so tensoring a bundle with $D^{-1}$ does not change its quantum numbers (see
footnote~\ref{fn:HQV}). Thus we could also put the up antiquark in $\Lambda^2C\otimes D^{-1}$, and leave all the other assignments alone. Without
the volume form, the two assignments differ:
\be\label{eq:twoassignments}
\begin{array}{l|c|c}
 \text{bundle of }u^c & \text{up-type Yukawa contraction in} & \text{determinant line of fermions}\\ \hline
 \Lambda^2C & D & D^3\\
 \Lambda^2C\otimes D^{-1} & D\otimes D^{-1}\cong\mathbf1 & D^3\otimes D^{-3}\cong\mathbf1
\end{array}
\ee
(The factor of $D^{-3}$ is due to the three colours of the up antiquark; cf.\ \eqref{eq:detmatter}.) So, under the new assignment, we no longer need a volume form in order to write down the Yukawa
term, or in order for the mixed gauge--gravitational anomaly to cancel.\footnote{The alternative
assignment has a precedent in the noncommutative-geometry formulation
of the Standard Model: see \citet[eq.~(3.19)]{AlvarezGraciaBondiaMartin1995}
and \citet[\S6.4]{MartinGraciaBondiaVarilly1998}, who observe that the
mixed gravitational anomaly is absent before unimodularity is
imposed.}

But without a volume form the group has acquired an extra circle. In the notation of \S\ref{sec:quantisation}, let the vectors of $C$ and $W$ have
charges $p$ and $q$. Then we can take the extra circle to be the one with $q=0$, for which the charges are
\be\label{eq:baryon}
\begin{array}{c|c|c|c|c|c}
 q_L & u^c & d^c & \ell_L & e^c & h\\ \hline
 p & -p & -p & 0 & 0 & 0
\end{array}
\ee
i.e.\ they are proportional to baryon number. But baryon number cannot be gauged, since it has a mixed anomaly with $\SU(2)$. For this anomaly to cancel, the
charges of the left-handed quarks (one for each colour) and of the left-handed lepton must add up to zero, i.e.
\be\label{eq:weakanomaly}
 3(p+q)-q=3p+2q=0 .
\ee
But $3p+2q$ is the charge of $D$. So the group must preserve a volume form on $C\oplus W$, just as before; and we have been led to the same structure, albeit by a
different anomaly.

Finally, we also have a reason to prefer the original assignment. As I remarked in \S\ref{sec:assembly}, we can specify
$E^*\oplus\Lambda^2E$ without knowing how $E$ splits; whereas the new assignment treats one of the three summands of $\Lambda^2E$ differently from the other two. Suppose
that we allow any number of factors of $D=\Lambda^5E$, but still require that the fermion bundle can be specified without the splitting:
\be\label{eq:twists}
 \mathcal F_{a,b}(E)=(E^*\otimes D^a)\oplus(\Lambda^2E\otimes D^b),\qquad a,b\in\Z .
\ee
Then, with the Higgs in $W$ as before, the up-type Yukawa contraction takes its values in $D^{1+2b}$, and the determinant line of the fermions is $D^{3+5a+10b}$. The first exponent is odd and
the second is not divisible by five, and so neither can vanish. Thus, for \emph{all} of these assignments, we need the volume form both for the Yukawa term and for the cancellation of the mixed anomaly.

\FloatBarrier
\begingroup
\interlinepenalty=10000
\bibliographystyle{plainnat}
\bibliography{Global_form,Global_form_PoP_v10_extra,Global_form_PoP_v16_extra}

\begin{thebibliography}{31}
\providecommand{\natexlab}[1]{#1}
\providecommand{\url}[1]{\texttt{#1}}
\expandafter\ifx\csname urlstyle\endcsname\relax
  \providecommand{\doi}[1]{doi: #1}\else
  \providecommand{\doi}{doi: \begingroup \urlstyle{rm}\Url}\fi

\bibitem[Agricola(1998)]{Agricola1998}
Ilka Agricola.
\newblock {Covering groups and the standard elementary particle model}.
\newblock \emph{Nuclear Physics B}, 518\penalty0 (3):\penalty0 729--744, 1998.
\newblock \doi{10.1016/S0550-3213(98)00101-1}.
\newblock arXiv:hep-th/9801011.

\bibitem[Aharony et~al.(2013)Aharony, Seiberg, and Tachikawa]{Aharony_lines}
Ofer Aharony, Nathan Seiberg, and Yuji Tachikawa.
\newblock {Reading between the Lines of Four-dimensional Gauge Theories}.
\newblock \emph{Journal of High Energy Physics}, 2013\penalty0 (8):\penalty0
  115, 2013.
\newblock \doi{10.1007/JHEP08(2013)115}.
\newblock arXiv:1305.0318 [hep-th].

\bibitem[Alonso et~al.(2025)Alonso, Dimakou, Ha, and Khoze]{Alonso2025}
Rodrigo Alonso, Despoina Dimakou, Yunji Ha, and Valentin~V. Khoze.
\newblock {Charge Quantisation, Monopoles and Emergent Symmetry in the Standard
  Model and its Embeddings}.
\newblock \emph{Journal of High Energy Physics}, 2025\penalty0 (12):\penalty0
  121, 2025.
\newblock \doi{10.1007/JHEP12(2025)121}.
\newblock arXiv:2507.01777 [hep-ph].

\bibitem[Alonso et~al.(2026)Alonso, Chadha-Day, Dimakou, Ha, and
  Khoze]{ACDK2026}
Rodrigo Alonso, Francesca Chadha-Day, Despoina Dimakou, Yunji Ha, and
  Valentin~V. Khoze.
\newblock {Dyonic lattices, $\theta$-angles and axions in the Standard Model}.
\newblock arXiv:2606.20319 [hep-ph], 2026.

\bibitem[Alvarez et~al.(1995)Alvarez, Gracia-Bond{\'i}a, and
  Mart{\'i}n]{AlvarezGraciaBondiaMartin1995}
Enrique Alvarez, Jos{\'e}~M. Gracia-Bond{\'i}a, and C.~P. Mart{\'i}n.
\newblock {Anomaly cancellation and the gauge group of the standard model in
  NCG}.
\newblock \emph{Physics Letters B}, 364:\penalty0 33--40, 1995.
\newblock \doi{10.1016/0370-2693(95)01051-3}.
\newblock arXiv:hep-th/9506115.

\bibitem[Alvarez-Gaum{\'e} and Witten(1984)]{AlvarezGaumeWitten1984}
Luis Alvarez-Gaum{\'e} and Edward Witten.
\newblock {Gravitational Anomalies}.
\newblock \emph{Nuclear Physics B}, 234\penalty0 (2):\penalty0 269--330, 1984.
\newblock \doi{10.1016/0550-3213(84)90066-X}.

\bibitem[Baez and Huerta(2010)]{BaezHuerta}
John~C. Baez and John Huerta.
\newblock {The Algebra of Grand Unified Theories}.
\newblock \emph{Bulletin of the American Mathematical Society}, 47\penalty0
  (3):\penalty0 483--552, 2010.
\newblock \doi{10.1090/S0273-0979-10-01294-2}.
\newblock arXiv:0904.1556 [hep-th].

\bibitem[Baez and Muniain(1994)]{BaezMuniain1994}
John~C. Baez and Javier~P. Muniain.
\newblock \emph{{Gauge Fields, Knots and Gravity}}, volume~4 of \emph{Series on
  Knots and Everything}.
\newblock World Scientific, Singapore, 1994.

\bibitem[Bilal(2008)]{Bilal2008}
Adel Bilal.
\newblock {Lectures on Anomalies}.
\newblock arXiv:0802.0634, 2008.

\bibitem[Davighi et~al.(2020)Davighi, Gripaios, and
  Lohitsiri]{DavighiGripaiosLohitsiri2020}
Joe Davighi, Ben Gripaios, and Nakarin Lohitsiri.
\newblock {Global anomalies in the Standard Model(s) and Beyond}.
\newblock \emph{Journal of High Energy Physics}, 2020\penalty0 (7):\penalty0
  232, 2020.
\newblock \doi{10.1007/JHEP07(2020)232}.
\newblock arXiv:1910.11277 [hep-th].

\bibitem[Deligne(1982)]{Deligne1982Hodge}
Pierre Deligne.
\newblock {Hodge Cycles on Abelian Varieties}.
\newblock In \emph{Hodge Cycles, Motives, and Shimura Varieties}, volume 900 of
  \emph{Lecture Notes in Mathematics}, pages 9--100. Springer, 1982.
\newblock \doi{10.1007/978-3-540-38955-2_3}.
\newblock Notes by J.~S. Milne.

\bibitem[Derdzinski(1992)]{Derdzinski}
Andrzej Derdzinski.
\newblock \emph{{Geometry of the Standard Model of Elementary Particles}}.
\newblock Springer, 1992.
\newblock \doi{10.1007/978-3-642-50310-8}.

\bibitem[Dirac(1931)]{Dirac1931}
Paul A.~M. Dirac.
\newblock {Quantised Singularities in the Electromagnetic Field}.
\newblock \emph{Proceedings of the Royal Society of London A}, 133\penalty0
  (821):\penalty0 60--72, 1931.
\newblock \doi{10.1098/rspa.1931.0130}.

\bibitem[Dor{\v s}ner and Fileviez~P{\'e}rez(2005)]{DorsnerPerez2005}
Ilja Dor{\v s}ner and Pavel Fileviez~P{\'e}rez.
\newblock {Unification without Supersymmetry: Neutrino Mass, Proton Decay and
  Light Leptoquarks}.
\newblock \emph{Nuclear Physics B}, 723:\penalty0 53--76, 2005.
\newblock \doi{10.1016/j.nuclphysb.2005.06.016}.
\newblock arXiv:hep-ph/0504276.

\bibitem[Garc{\'i}a-Etxebarria and Montero(2019)]{GarciaMontero2019}
I{\~n}aki Garc{\'i}a-Etxebarria and Miguel Montero.
\newblock {Dai--Freed anomalies in particle physics}.
\newblock \emph{Journal of High Energy Physics}, 2019\penalty0 (8):\penalty0
  003, 2019.
\newblock \doi{10.1007/JHEP08(2019)003}.
\newblock arXiv:1808.00009 [hep-th].

\bibitem[Geng and Marshak(1989)]{GengMarshak}
C.~Q. Geng and R.~E. Marshak.
\newblock {Uniqueness of Quark and Lepton Representations in the Standard Model
  from the Anomalies Viewpoint}.
\newblock \emph{Physical Review D}, 39\penalty0 (2):\penalty0 693--696, 1989.
\newblock \doi{10.1103/PhysRevD.39.693}.

\bibitem[Gomes(2025{\natexlab{a}})]{Gomes_internal}
Henrique Gomes.
\newblock {Gauge Theory Without Principal Fiber Bundles}.
\newblock \emph{Philosophy of Science}, 92\penalty0 (3):\penalty0 511--527,
  2025{\natexlab{a}}.
\newblock \doi{10.1017/psa.2024.49}.

\bibitem[Gomes(2025{\natexlab{b}})]{Gomes_particles}
Henrique Gomes.
\newblock {Charge quantisation without compactness: the Higgs and Yukawa
  mechanisms from matter geometry}, 2025{\natexlab{b}}.
\newblock arXiv:2509.25276 [physics.hist-ph]. Versions 1--6 were titled
  \emph{Particles before Symmetry}.

\bibitem[Gomes and Muntz(2026)]{GomesMuntzAnomalies}
Henrique Gomes and Benjamin Muntz.
\newblock {Fermionic anomalies from structured vector bundles}.
\newblock Unpublished manuscript, 2026.

\bibitem[Herrera and {Quintero V{\'e}lez}(2019)]{HerreraQuinteroVelez2019}
Rafael Herrera and Alexander {Quintero V{\'e}lez}.
\newblock {A $\mathrm{U}(2)\times\mathrm{U}(3)$ gauge theory extension of the
  standard model}.
\newblock \emph{Journal of Geometry and Physics}, 141:\penalty0 45--64, 2019.
\newblock \doi{10.1016/j.geomphys.2019.03.004}.
\newblock arXiv:1707.09367.

\bibitem[Herrero-Brocal et~al.(2025)Herrero-Brocal, Perez-Soler, and
  Vicente]{HerreroBrocal2025}
Antonio Herrero-Brocal, Javier Perez-Soler, and Avelino Vicente.
\newblock {Beyond $SU(N)$: $U(3)\times U(2)$ as the underlying symmetry of the
  strong and electroweak interactions}.
\newblock arXiv:2512.14839 [hep-ph], 2025.

\bibitem[Hucks(1991)]{Hucks}
Joseph Hucks.
\newblock {Global Structure of the Standard Model, Anomalies, and Charge
  Quantization}.
\newblock \emph{Physical Review D}, 43\penalty0 (8):\penalty0 2709--2717, 1991.
\newblock \doi{10.1103/PhysRevD.43.2709}.

\bibitem[Lange(2011)]{Lange2011}
Marc Lange.
\newblock {Conservation Laws in Scientific Explanations: Constraints or
  Coincidences?}
\newblock \emph{Philosophy of Science}, 78\penalty0 (3):\penalty0 333--352,
  2011.
\newblock \doi{10.1086/660299}.

\bibitem[Lange(2016)]{Lange2016}
Marc Lange.
\newblock \emph{{Because Without Cause: Non-Causal Explanations in Science and
  Mathematics}}.
\newblock Oxford University Press, New York, 2016.
\newblock \doi{10.1093/acprof:oso/9780190269487.001.0001}.

\bibitem[Li(1974)]{Li1974}
Ling-Fong Li.
\newblock {Group Theory of the Spontaneously Broken Gauge Symmetries}.
\newblock \emph{Physical Review D}, 9\penalty0 (6):\penalty0 1723--1739, 1974.
\newblock \doi{10.1103/PhysRevD.9.1723}.

\bibitem[Lohitsiri and Tong(2020)]{LohitsiriTong}
Nakarin Lohitsiri and David Tong.
\newblock {Hypercharge Quantisation and Fermat's Last Theorem}.
\newblock \emph{SciPost Physics}, 8\penalty0 (1):\penalty0 009, 2020.
\newblock \doi{10.21468/SciPostPhys.8.1.009}.
\newblock arXiv:1907.00514 [hep-th].

\bibitem[Mart{\'i}n et~al.(1998)Mart{\'i}n, Gracia-Bond{\'i}a, and
  V{\'a}rilly]{MartinGraciaBondiaVarilly1998}
C.~P. Mart{\'i}n, Jos{\'e}~M. Gracia-Bond{\'i}a, and Joseph~C. V{\'a}rilly.
\newblock {The Standard Model as a noncommutative geometry: the low energy
  regime}.
\newblock \emph{Physics Reports}, 294:\penalty0 363--406, 1998.
\newblock arXiv:hep-th/9605001.

\bibitem[Minahan et~al.(1990)Minahan, Ramond, and Warner]{MinahanRamondWarner}
Joseph~A. Minahan, Pierre Ramond, and R.~C. Warner.
\newblock {Comment on Anomaly Cancellation in the Standard Model}.
\newblock \emph{Physical Review D}, 41\penalty0 (2):\penalty0 715--716, 1990.
\newblock \doi{10.1103/PhysRevD.41.715}.

\bibitem[Takenaka et~al.(2020)]{Takenaka2020}
A.~Takenaka et~al.
\newblock {Search for Proton Decay via $p\to e^+\pi^0$ and $p\to\mu^+\pi^0$
  with an Enlarged Fiducial Volume in Super-Kamiokande I--IV}.
\newblock \emph{Physical Review D}, 102:\penalty0 112011, 2020.
\newblock \doi{10.1103/PhysRevD.102.112011}.
\newblock arXiv:2010.16098 [hep-ex].

\bibitem[Tong(2017)]{Tong_lines}
David Tong.
\newblock {Line Operators in the Standard Model}.
\newblock \emph{Journal of High Energy Physics}, 2017\penalty0 (7):\penalty0
  104, 2017.
\newblock \doi{10.1007/JHEP07(2017)104}.
\newblock arXiv:1705.01853 [hep-th].

\bibitem[Wu and Yang(1975)]{WuYang1975}
Tai~Tsun Wu and Chen~Ning Yang.
\newblock {Concept of Nonintegrable Phase Factors and Global Formulation of
  Gauge Fields}.
\newblock \emph{Physical Review D}, 12\penalty0 (12):\penalty0 3845--3857,
  1975.
\newblock \doi{10.1103/PhysRevD.12.3845}.

\end{thebibliography}
\endgroup
\end{document}